\documentclass[fleqn,usenatbib]{mnras}

\usepackage{newtxtext,newtxmath}

\usepackage[T1]{fontenc}

\DeclareRobustCommand{\VAN}[3]{#2}
\let\VANthebibliography\thebibliography
\def\thebibliography{\DeclareRobustCommand{\VAN}[3]{##3}\VANthebibliography}

\usepackage{graphicx}   
\usepackage{amsmath}    

\newcommand{\msol}{M$_{\odot}$}
\newcommand{{{\logm}}}{log(M$_\star$/\msol)}

\title[Population Gradients in Hector Ellipticals]{Hector Galaxy Survey: Stellar Population Gradients in Elliptical Galaxies Out to Two Effective Radii Across Clusters, Infall Regions, Groups, and the Field}

\author[J. H. Lee et al.]{Joon Hyeop Lee$^{1}$\thanks{E-mail: jhl@kasi.re.kr}, Minje Beom$^{1}$, Mina Pak$^{1}$, Jiwon Chung$^{1}$, Sree Oh$^{2}$, Kyuseok Oh$^{1}$, Andrei Ristea$^{3,4}$, 
\newauthor
Hyunjin Jeong$^{1}$, Jong Chul Lee$^{1}$, Sarah M. Sweet$^{5,6}$, Julia J. Bryant$^{7}$, Jesse van de Sande$^{8}$, 
\newauthor
Scott M. Croom$^{7}$, Matt S. Owers$^{6,9,10}$, Caroline Foster$^{8}$, Seok-Joo Joo$^{1}$, Pratyush Kumar Das$^{5}$, 
\newauthor
Stefania Barsanti$^{7}$, Sujeeporn Tuntipong$^{6,7}$, Madusha L. P. Gunawardhana$^{7}$, Matthew Colless$^{11}$,
\newauthor
Ross Zhelem$^{12}$, Ellen Houston$^{12}$, Robert Content$^{12}$, Ayoan Salim Sadman$^{7,13}$, Barnaby Norris$^{7}$, 
\newauthor
Seong-Sik Min$^{14}$, Jon Lawrence$^{14}$, Gurashish Singh Bhatia$^{7}$, Adeline Haobing Wang$^{14}$
\\
$^{1}$Korea Astronomy and Space Science Institute, Daejeon 34055, Republic of Korea \\
$^{2}$Department of Astronomy and Yonsei University Observatory, Yonsei University, Seoul 03722, Republic of Korea \\
$^{3}$Centre for Astrophysics and Supercomputing, Swinburne University of Technology, Hawthorn, Victoria 3122, Australia \\
$^{4}$ARC Centre of Excellence in Optical Microcombs for Breakthrough Science (COMBS) \\
$^{5}$School of Mathematics and Physics, University of Queensland, Brisbane, QLD 4072, Australia \\
$^{6}$ARC Centre of Excellence for All-Sky Astrophysics in 3 Dimensions (ASTRO 3D), Australia \\
$^{7}$Sydney Institute for Astronomy (SIfA), School of Physics, The University of Sydney, NSW 2006, Australia \\
$^{8}$School of Physics, University of New South Wales, Sydney, NSW 2052, Australia \\
$^{9}$School of Mathematical and Physical Sciences, Macquarie University, Sydney, NSW 2109, Australia \\
$^{10}$Astrophysics and Space Technologies Research Centre, Macquarie University, Sydney, NSW 2109, Australia \\
$^{11}$Research School of Astronomy and Astrophysics, Australian National University, Canberra, ACT 2611, Australia \\
$^{12}$Astralis-AAO, Australian Astronomical Optics, Faculty of Science and Engineering, Macquarie University, NSW 2109, Australia \\
$^{13}$School of Aerospace, Mechanical and Mechatronic Engineering, Faculty of Engineering, The University of Sydney, NSW, Australia \\
$^{14}$Astralis-USydney, School of Physics, University of Sydney, NSW 2006, Australia
}

\date{Accepted 2026 December 21. Received 2026 November 24; in original form 2026 August 17}

\pubyear{2026}

\begin{document}
\label{firstpage}
\pagerange{\pageref{firstpage}--\pageref{lastpage}}
\maketitle

\begin{abstract}
We investigate stellar population gradients in elliptical galaxies across galaxy clusters, infall regions, groups and the field, using early Hector Galaxy Survey observations, combined with data from the Sydney-AAO Multi-object Integral field spectrograph (SAMI) Galaxy Survey. The integral field spectroscopy cubes are binned using apertures defined by isophotal ellipses, and full spectral fitting is used to estimate mass-weighted mean stellar populations within one effective radius ($R_e$; inner region) and between $R_e$ and $2R_e$ (outer region). The environments of 348 ellipticals are classified into clusters (further subdivided into centre, intermediate, and outskirts), groups, and the field.
Elliptical galaxies tend to show more negative metallicity gradients with increasing stellar mass, turning positive toward the low-mass end ($9.5 \leq$ {\logm} $< 10.0$), implying a greater susceptibility of less massive ellipticals to environmental disturbances. 
The sole massive elliptical ({\logm} $\geq 11.0$) in cluster centres shows a flat age gradient alongside a negative metallicity gradient, whereas those in the field show negative age gradients but flat metallicity gradients, on average. This may hint at differing evolutionary pathways of massive ellipticals depending on environment, although this possibility cannot be tested statistically given the small sample. Infall-region and group ellipticals show intermediate properties, consistent with a role for pre-processing in their evolution.
The inner regions of low-mass ellipticals located closer to cluster centres and in groups tend to be older and more metal-rich, because young, metal-poor systems are confined to less dense environments. These young, metal-poor low-mass ellipticals may result from pristine gas accretion or gas-rich mergers. 
\end{abstract}




\section{INTRODUCTION}\label{intro}

Numerous studies on galaxy formation over the past several decades have shown that the inner and outer regions of galaxies often undergo distinct evolutionary pathways. The typical halo growth of galaxies is thought to proceed in two phases: an early ($z\gtrsim2-3$) rapid collapse characterised by multiple major merger events and in-situ starbursts that builds the central body, followed by a late ($z\lesssim2-3$) gradual accretion of ex-situ material onto the outer regions \citep{coo09,coo10,ose10,van10,for11,dri13,hua13,mod17}. Although this scheme captures a broad statistical trend rather than being true for all individual galaxies, it highlights the importance of distinguishing between the inner and outer regions of galaxies in order to obtain a clearer picture of galaxy formation.

The analysis of stellar population gradients provides a simple, direct, and long-standing means to probe the evolutionary processes of galaxies by comparing stellar populations in their inner and outer regions. Since the observation that the photometric colours of early-type galaxies tend to become bluer with increasing radius \citep{str76}, numerous studies have made extensive efforts to characterise the detailed properties of colour gradients and to uncover their physical origin \citep[e.g.][]{fra89,fra90,tam00,can05,lab05,suh10,kim13}. Photometric colour gradients arise from spatial variations in both stellar age and metallicity, leading to a well-known degeneracy between these effects. However, given the limitations of photometric colours in disentangling age and metallicity \citep[e.g.][]{ber05,wu05,gal06,kav07,che24}, many works instead relied on spectroscopic observations \citep[e.g.][]{sha83,car93,spo09,spo10,pas14} and, more recently, integral field spectroscopy \citep[IFS; e.g.][]{sco13,san14a,san14b,fer19,oya19,bar21,par21,yoo23,nan24} to derive more precise and reliable stellar population gradients.

Various factors may influence the stellar population gradients of galaxies. Even in systems that form through a single collapse rather than a two-phase process, galactic feedback from supernovae is known to produce negative metallicity gradients by expelling enriched gas from the outer regions of galaxies, where the gravitational potential is shallow \citep{kob99, kob04, gen17, cha22, ibr25}. 
The direction of star formation quenching is also an important factor in shaping both age and metallicity gradients \citep{lia17, lin19, blu20}. If intrinsic processes such as active galactic nucleus feedback dominate, quenching is expected to proceed in an inside-out manner, resulting in mean stellar ages that decrease towards the galaxy outskirts \citep[e.g.][]{tac15,ell18,nel21}. Conversely, if environmental effects such as ram-pressure stripping dominate, quenching would occur outside-in, leading to a reversed age gradient \citep[e.g.][]{koo04,fos18,pfe22}. In such cases, metallicity gradients are also expected to be correspondingly affected, although this signature may be diluted if quenching proceeds rapidly. 

Among intrinsic drivers of galaxy evolution, stellar mass is considered one of the most fundamental quantities, and is therefore expected to have a significant impact on stellar population gradients.
For example, in a study of stellar population gradients out to $\sim 2 R_e$ of 96 passive central galaxies in the Sydney-AAO Multi-object Integral field spectrograph \citep[SAMI;][]{cro12} Galaxy Survey \citep{bry15}, \citet{san20} found that negative metallicity gradients become shallower and slightly positive $\alpha$-abundance gradients become more negative with increasing stellar mass, while no significant mass dependence is observed for age gradients. Subsequently, using a sample of 1,900 early- and late-type galaxies from the Sloan Digital Sky Survey IV Mapping Nearby Galaxies at Apache Point Observatory (MaNGA) survey \citep{bun15,dro15}, \citet{par21} showed that both age and metallicity exhibit steeper negative gradients within 1 $R_e$ in more massive galaxies, although this trend can change substantially when the radial range is extended to 1.5 $R_e$.

Merging is a crucial process that can significantly alter stellar population gradients \citep{kob04,rup10a,rup10b,tor12,tis22,ven24,ibr25,gar25}. For example, using numerical simulations, \citet{dim09} found that a merger between two elliptical galaxies with identical initial metallicity gradients tends to flatten the metallicity gradient of the remnant, whereas the pre-merger gradient can be preserved if the companion's gradient is sufficiently steep.
Environmental effects on stellar population gradients have also been identified in observational studies. By comparing 1,010 MaNGA early-type galaxies (ETGs) at $z<0.15$ with toy models, \citet{oya19} showed that stellar populations in the outer regions (between $R_e$ and $2R_e$) may contain ex-situ stars contributing approximately up to $20\% - 80\%$ of the projected stellar mass, depending on the total stellar mass of the galaxy. 
Furthermore, based on an analysis of 208 ETGs at $z<0.06$ using the MaNGA data, \citet{yoo23} reported a strong correlation between the presence of tidal features and metallicity gradients, finding that ETGs with tidal features tend to exhibit less negative or even positive gradients compared to those without tidal features. These studies suggest that environmental processes, such as tidal interactions, affect the development of stellar populations in the outskirts of galaxies, or even redistribute stars.

Because the frequency and strength of environmental disturbances depend strongly on the large-scale environment, stellar population gradients are naturally expected to be influenced by large-scale structure. Using a sample of 522 ETGs from the SAMI Galaxy Survey, \citet{fer19} found some differences in metallicity gradients between cluster and field environments after controlling for several fundamental galaxy properties (e.g. stellar mass, velocity dispersion, and surface mass density), although these differences are only marginally significant. 
This comparison was made possible by the SAMI Galaxy Survey's unique design, which systematically targeted both cluster and field galaxies --- a strategy not commonly adopted by contemporaneous IFS surveys, and one that the Hector Galaxy Survey \citep[][and J. J. Bryant et al. in preparation]{bry24,oh25} has since expanded upon. However, because the SAMI clusters were observed only within approximately one virial radius \citep{owe17}, the behaviour of stellar population gradients in cluster infall regions fell outside the scope of the SAMI study.

It has long been established that galaxies entering clusters undergo rapid outside-in quenching driven by environmental mechanisms such as ram-pressure stripping or harassment \citep{far80,moo96,aba99,ebe14,smi15,owe19,wan22,par23,cak25,pog25}. However, growing evidence suggests that galaxies begin to experience significant environmental effects even before crossing the cluster virial radius, namely in the infall regions and in galaxy groups. Both numerical and observational studies have argued that pre-processing in these environments --- whether through group membership prior to cluster infall or through interactions in the infall regions themselves --- can accelerate galaxy evolution to a degree comparable to that of post-processing in galaxy clusters \citep{fuj04,mcg09,wet13,hai15,yoo15,rhe17,bia18,bah19,chu21,che24}. 
The Hector Galaxy Survey, with its extended cluster coverage reaching well into the infall regions, now opens the door to systematic IFS investigations of galaxies across the full cluster environment --- from the centre to the infall regions.

Studying stellar population gradients provides a powerful means of probing galaxy formation across all morphological types. However, disc galaxies involve additional complexities---such as bulge formation mechanisms, disc assembly processes, and varying bulge-to-disc ratios---and are being examined in a separate project within the Hector team. Here, we therefore focus on elliptical galaxies, which can generally be approximated as single-component systems, allowing for more straightforward analysis and interpretation. Moreover, the predominantly old stellar populations of elliptical galaxies generally preserve clear imprints of past formation and assembly processes, making them well-suited for testing galaxy formation scenarios \citep[e.g.][]{hoy66,got75,lar75,car84,kor89,bre96,zep97,tan98}.

In this paper, we explore the stellar populations of elliptical galaxies using the internal early data release of the Hector Galaxy Survey, supplemented with data from the SAMI Galaxy Survey. We investigate their mass-weighted mean stellar ages and metallicities by dividing each galaxy into inner and outer regions. Those properties are compared across different environments, including cluster centres, cluster infall regions, groups, and the field, in order to examine how environment influences the evolution of stellar population gradients in elliptical galaxies.
This paper is organised as follows. Section~\ref{data} introduces the dataset and describes the sample selection. Section~\ref{method} explains how the inner and outer regions of each elliptical galaxy are defined and how mass-weighted mean stellar populations are estimated from the integrated spectra in these regions. In Section~\ref{result}, we present the main results, including the stellar populations as a function of stellar mass for the inner and outer regions, and the statistical analyses of the subsamples divided by stellar mass and environment. Section~\ref{discuss} discusses these results, and finally, Section~\ref{conclude} summarises our conclusions.
Throughout this paper, we adopt the cosmological parameters: $h = 0.7$, $\Omega_\Lambda = 0.7$, and $\Omega_M = 0.3$.

\section{DATA AND SAMPLE}\label{data}

\subsection{Data}

\subsubsection{Hector Galaxy Survey}

The Hector Galaxy Survey is a new IFS program on the 3.9-metre Anglo-Australian Telescope (AAT), which commenced in 2023. As the successor to the SAMI Galaxy Survey, Hector targets up to 15,000 galaxies in total, drawn from the Wide Area VISTA Extra-Galactic Survey (WAVES) region \citep{dri16,dri19,kau25} together with additional cluster galaxies (M.~S.~Owers et al. in preparation). The survey spans redshift and stellar mass ranges of $0.0<z<0.1$ and $10^7<$ M$_\star$/{\msol} $<10^{12}$, respectively. This paper makes use of internal early science data from Hector, collected up to December 2024, which includes IFS data cubes for 1,513 galaxies.

Hector deploys 21 fused fibre bundles \citep[hexabundles;][]{bla11,bry11,bry14,bro18,wan19,wan20,wan23} across a 2-degree field of view, each with a $\sim 75\%$ fill factor. Individual bundles contain $61-169$ fibres of 1.6 arcsec diameter, corresponding to total integral field unit diameters of $15-27$ arcsec. With this configuration, approximately $70\%$ of galaxies are observed out to at least $2 R_e$. Two additional 37-core bundles are assigned to secondary standard stars for simultaneous calibration.
These hexabundles feed into two dual-arm spectrographs: 8 hexabundles connect to the original AAOmega spectrograph \citep{sha06}, previously used for SAMI, while the other 13 feed into the newly developed Spector spectrograph \citep{con18,moh22,zhe22,bry24}. 

AAOmega provides wavelength coverage of $3750 - 5750$ {\AA} in the blue arm ($R = 1882$, full width at half maximum (FWHM) = 2.55 {\AA}) and $6300 - 7400$ {\AA} in the red arm ($R = 4507$, FWHM = 1.52 {\AA}). Spector covers $3750 - 5850$ {\AA} in the blue arm ($R = 3429$, FWHM = 1.40 {\AA}) and $5750 - 7800$ {\AA} in the red arm ($R = 5667$, FWHM = 1.20 {\AA}). 
The reconstructed data cube has a pixel scale of 0.5 arcsec, with a median stellar point spread function (PSF) FWHM of 2.02 arcsec.
Further details of the Hector early data and the underlying data reduction pipeline procedures are presented in \citet{oh25}.

\subsubsection{SAMI Galaxy Survey}\label{sami}

We also make use of the SAMI Galaxy Survey's third and final data release \citep[DR3;][]{cro21}, which contains 3,068 individual galaxies spanning $0.004 < z < 0.095$ and $10^7<$ M$_\star$/{\msol} $<10^{12}$ \citep{bry15}, drawn from three equatorial fields of the Galaxy And Mass Assembly survey \citep[GAMA;][]{dri11} together with an additional set of eight galaxy clusters \citep{owe17}. 
The SAMI Galaxy Survey observations were conducted from 2013 to 2018, using the SAMI multi-object integral field spectrograph mounted on the AAT, which feeds light into the AAOmega dual-arm spectrograph \citep{sha06}. 
Detailed instrument specifications for AAOmega have been described in the previous section.
The reconstructed data cubes of SAMI have the same format as those of Hector, with a median PSF FWHM of 2.16 arcsec.

In addition to the IFS cubes, we also used the stellar masses, structural parameters, and morphological classes provided by the SAMI Galaxy Survey. Stellar masses follow the prescription of \citet{tay11} and \citet{bry15}, based on $i$-band magnitudes combined with $g - i$ colours. Effective radii for the SAMI sample were derived by applying the Multi-Gaussian Expansion method \citep[MGE;][]{ems94,cap02} to imaging from the Sloan Digital Sky Survey \citep{yor00} and the VST ATLAS Survey \citep{sha13}. The visual classification of galaxy morphology has been conducted by several SAMI members using RGB combined colour images from either the SDSS Data Release 9 or VST ATLAS surveys \citep{cro21}.

Table~\ref{cllist} summarises the basic properties of the galaxy clusters included in Hector (M.~S.~Owers in preparation) and SAMI \citep{owe17}. The Hector clusters are limited to those observed through 2024; in addition, Abell 151, Abell 3158, Abell 3266, and Abell 3391 are on the target list but had not been observed as of the end of 2024.
     
\begin{table*}
  \centering
  \caption{Galaxy clusters observed by Hector (through 2024) and SAMI}
  \label{cllist}
  \begin{tabular}{lrrclrlcc}
  \hline
  Name & \multicolumn{1}{c}{RA (J2000)} & \multicolumn{1}{c}{Dec. (J2000)} & Redshift & \multicolumn{3}{c}{$\sigma_{cl}$} & $R_{200}$ & Survey \\
  & \multicolumn{1}{c}{(deg)} & \multicolumn{1}{c}{(deg)} & & \multicolumn{3}{c}{(km s$^{-1}$)} & (Mpc) & \\
  \hline
  APMCC 917 & 335.39788 & $-29.23635$ & 0.0509 & & 492 & & 1.19 & SAMI \\
  Abell 168 & 18.81578 & $0.21349$ & 0.0449 & & 546 & & 1.32 & SAMI \\
  EDCC 442 & 6.38068 & $-33.04657$ & 0.0498 & & 583 & & 1.41 & SAMI \\
  Abell 4038 & 356.93781 & $-28.14066$ & 0.0293 & & 597 & & 1.46 & SAMI \\
  Abell 3880 & 336.97705 & $-30.57537$ & 0.0578 & & 660 & & 1.59 & SAMI \\
  Abell 2339 & 329.37261 &$-7.79569$ & 0.0580 & & 690 & & 1.66 & Hector \& SAMI \\
  Abell 3716 & 312.86000 & $-52.70700$ & 0.0460 & & 753 & & 1.72 & Hector \\
  Abell 3376 & 90.15290 & $-40.03260$ & 0.0465 & & 756 & & 1.65 & Hector \\
  Abell 119 & 14.06715 & $-1.25537$ & 0.0442 & & 840 & & 2.04 & Hector \& SAMI \\
  Abell 85 & 10.46021 & $-9.30318$ & 0.0549 & & 1002 & & 2.42 & Hector \& SAMI \\
  Abell 3667 & 303.09170 & $-56.81520$ & 0.0553 & & 1031 & & 2.22 & Hector \\
  Abell 3395 & 96.88000 & $-54.43740$ & 0.0510 & & 1272 & & 2.76 & Hector \\
  \hline
  \end{tabular}
\end{table*}  

\begin{figure*}
\centering
\includegraphics[width=1.6\columnwidth]{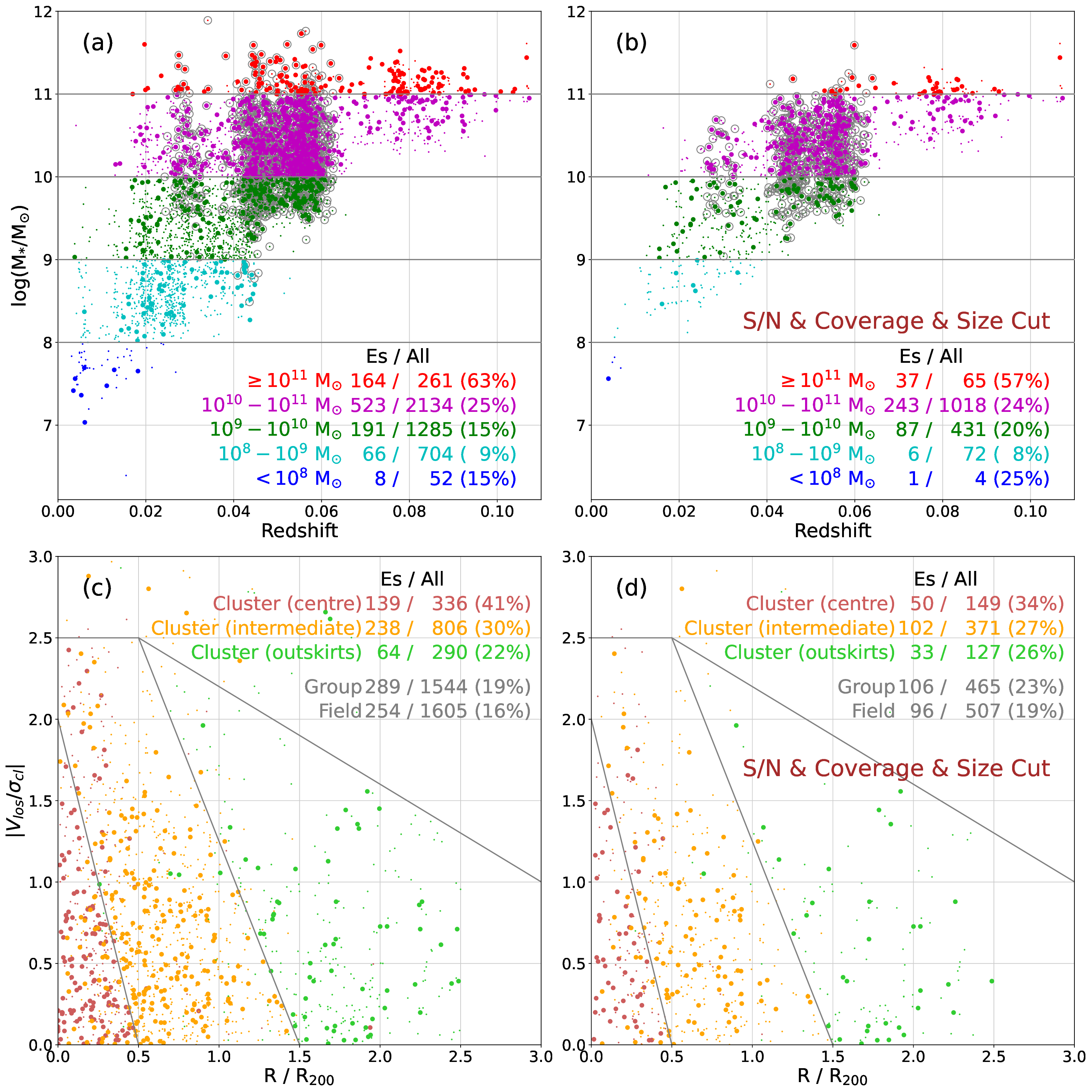}
\caption{(a) Stellar mass versus redshift distribution of galaxies in the early science data from Hector. Among the 4,581 Hector and SAMI galaxies (small dots), 984 are classified as elliptical galaxies (filled circles) based on visual inspection. A small fraction of galaxies with unreliable stellar mass measurements are not included in the figure. Cluster members are denoted as black open circles, which are defined in (c). (b) Same as (a), but showing only galaxies that satisfy the S/N, fibre bundle coverage, and effective radius criteria (see Section~\ref{binning}). Of the 1,619 galaxies, 387 are ellipticals.
(c) Distribution of cluster members in the projected phase-space diagram. Following \citet{rhe17}, the cluster environment was further classified into centre, intermediate, and outskirt zones. Galaxies not shown in this plot---i.e. those that are not cluster members---were further classified as group members or field galaxies (see Section~\ref{envcl}). (d) Same as (c), but showing only galaxies that satisfy the S/N, fibre bundle coverage, and effective radius criteria. In all panels, the numbers of elliptical galaxies (Es; before the slash) and of all galaxies (All; after the slash) are indicated for each subsample, along with the corresponding fraction of ellipticals. \label{subsam}}
\end{figure*}

\subsection{Sample Selection}\label{samsel}

\subsubsection{Selection of Elliptical Galaxies}\label{morcl}

Morphological classification of the Hector galaxies was performed via visual inspection by the Hector science team, based on deep single-band imaging from the Dark Energy Spectroscopic Instrument (DESI) Legacy Imaging Surveys \citep{des16a,des16b,zou17,dey19,zou22}. Each galaxy was independently classified by at least five team members, and the final morphological class was assigned based on a consensus derived from their combined evaluations.
In principle, S0 galaxies are excluded from the sample; however, a small number of S0s with very faint discs might be included due to the practical difficulty of distinguishing them from pure ellipticals in visual classifications.

Although this paper makes joint use of Hector and SAMI data, it should be noted that the morphological classification schemes and methods of the two surveys are not entirely consistent. Not only were the imaging data used for classification drawn from different sources and the classifications performed by different (although partially overlapping) groups of classifiers, but, more importantly, SAMI classifications were based on colour imaging, whereas Hector classifications relied on single-band imaging. In addition, the images used for the SAMI classifications were generally shallower than those used for Hector. As a result, it is possible that, within the SAMI classification, elliptical galaxies hosting young stellar populations were misclassified as non-elliptical on account of their colour. This effect may have been exacerbated by the shallower imaging, which made it more difficult to identify the presence of discs and may therefore have led to a greater reliance on colour when distinguishing between early- and late-type galaxies. Conversely, it is also possible that, within the Hector classification, non-elliptical galaxies were misclassified as elliptical owing to substructures that are not readily discernible in single-band imaging.
We will later compare the results from the two surveys to assess the impact of these differences on elliptical galaxy classification.

In this study, only galaxies classified within the SAMI scheme as `E' (unanimous classification as elliptical) or `E/S0' (mixed classifications between elliptical and S0) were included in the final sample. As noted above, therefore, it is possible that our sample of elliptical galaxies includes S0 galaxies with faint discs. It is worth noting that previous studies of stellar population gradients have often defined their samples not strictly as ellipticals but more broadly as early-type galaxies encompassing both E and S0 types. Furthermore, even if S0 galaxies with faint discs were included, the weak light contributed by such discs would have only a limited effect on the measured stellar population properties; the results would therefore predominantly reflect the characteristics of the bulge rather than the disc, and massive classical bulges are known to share many properties in common with elliptical galaxies \citep[e.g.][]{kor82,ren99,fis16} \citep[but see also][]{gad09,lau10,kim16}.

Out of 4,581 (1,513 Hector + 3,068 SAMI) galaxies, 984 (423 Hector + 561 SAMI) galaxies are classified as ellipticals. The relatively large fraction of elliptical galaxies may reflect the fact that a significant portion of our targets reside in clusters \citep{dre80}, although we cannot rule out the possibility that some S0 galaxies with faint discs are also included in the sample. 
The final sample of elliptical galaxies satisfying the signal-to-noise (S/N), fibre bundle coverage, and effective radius criteria (see Section~\ref{binning}), with stellar masses greater than $10^{9.5}$ {\msol}, consists of 348 (168 Hector + 180 SAMI) galaxies.

\begin{figure*}
\centering
\includegraphics[width=1.6\columnwidth]{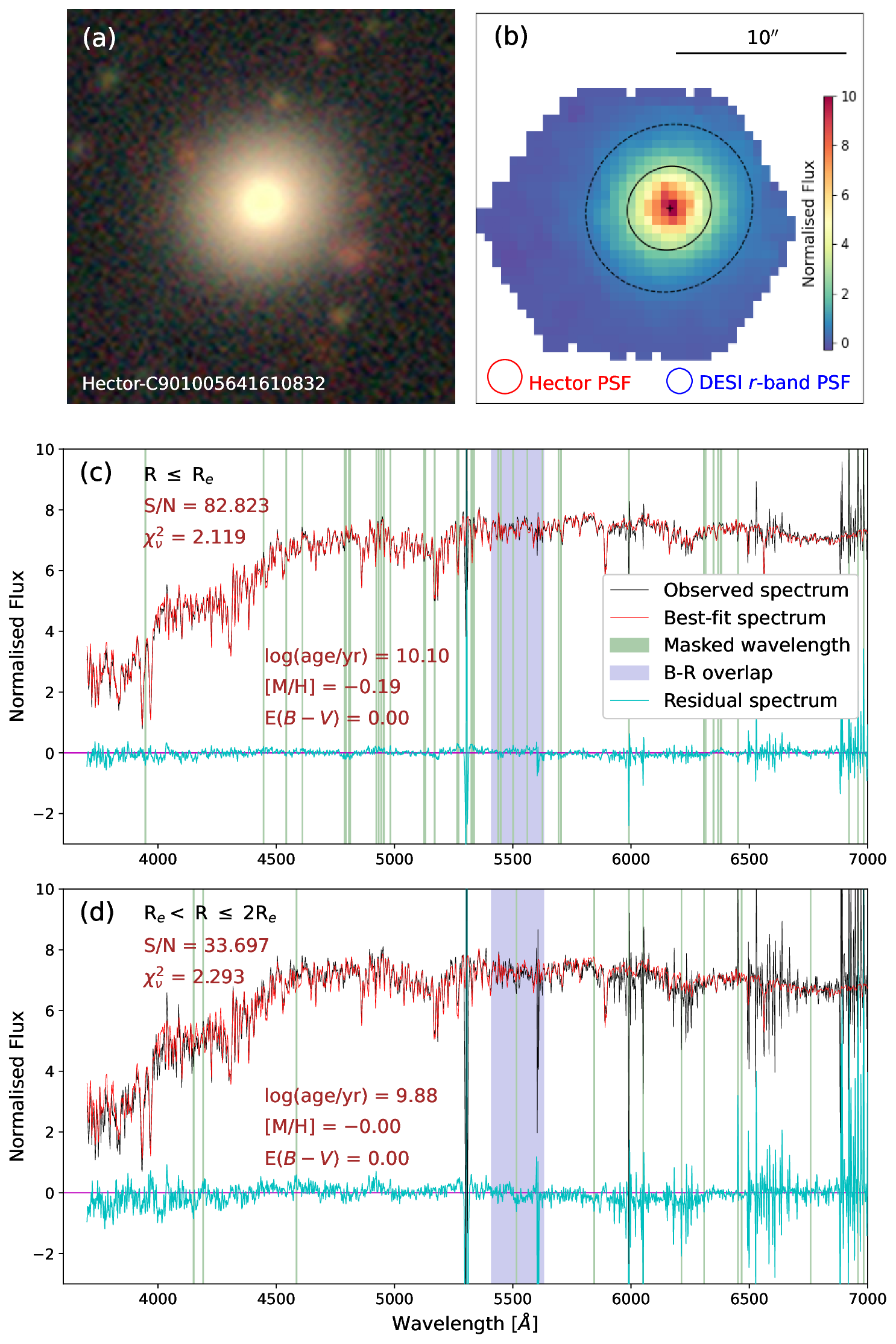}
\caption{An example illustrating the binning apertures and full spectral fitting procedure for one target galaxy, Hector-C901005641610832. (a) Colour image retrieved from the DESI Legacy Imaging Surveys. (b) Wavelength-integrated flux map from the Hector observations, shown over the same field of view as in (a), overlaid with an effective isophotal ellipse (solid ellipse) and an ellipse with twice the effective radius (dashed ellipse), which are used as binning apertures. PSF sizes are indicated by circles, with red for the Hector Galaxy Survey (FWHM = $2.02''$) and blue for the DESI Legacy Survey ($r$ band; FWHM = $1.49''$). (c) Full spectral fitting performed with \texttt{pPXF} using the sMILES simple stellar population models for the spectrum integrated within the one effective radius ellipse. The observed, best-fit, and residual (observed $-$ best-fit) spectra are shown as a function of rest-frame wavelength. The masked wavelength regions determined by \texttt{pPXF} and the wavelength region where the blue and red arms overlap (B-R overlap) are also indicated. (d) Same as (c), except the integrated spectrum covers the range $R_e < R \leq 2R_e$. \label{fitting}}
\end{figure*}

\begin{figure}
\centering
\includegraphics[width=\columnwidth]{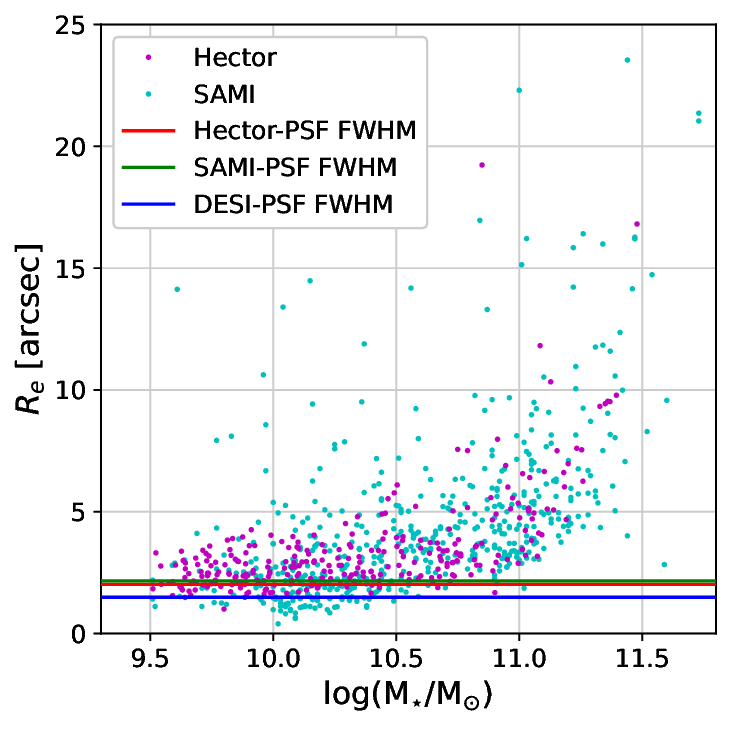}
\caption{Effective radii of elliptical galaxies in the Hector and SAMI surveys as a function of stellar mass. The median PSF FWHM values for Hector ($2.02''$), SAMI ($2.16''$), and DESI ($1.49''$) are also indicated for comparison. \label{redist}}
\end{figure}

\begin{figure}
\centering
\includegraphics[width=\columnwidth]{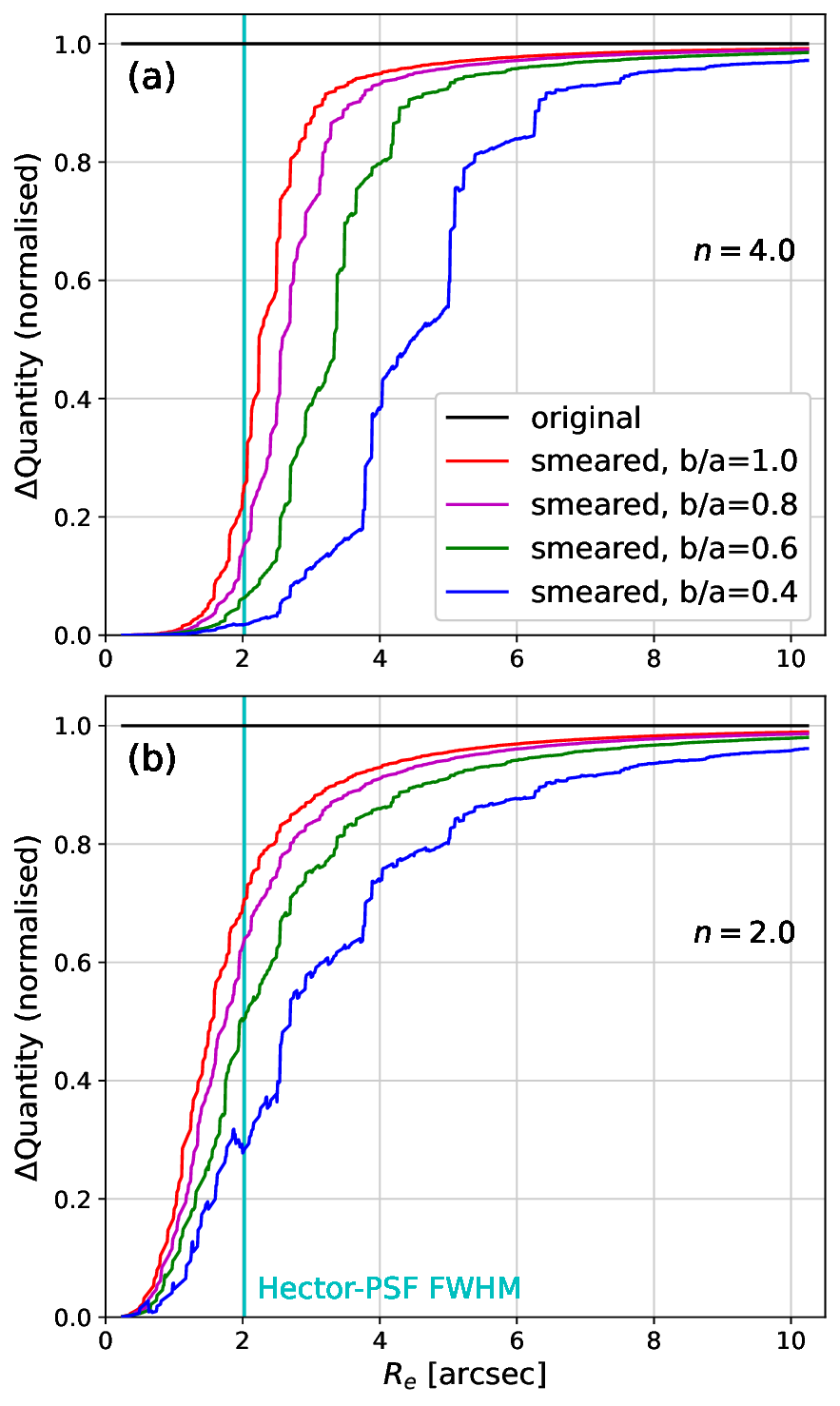}
\caption{Toy-model simulations of the effects of PSF smearing on gradients in physical quantities. The variation in the measured gradient resulting from Gaussian PSF smearing (FWHM = $2.02''$) is shown as a function of the galaxy's effective radius and axis ratio (b/a), assuming an intrinsic gradient of unity. (a) S{\'e}rsic index $n=4.0$. (b) S{\'e}rsic index $n=2.0$. \label{smear}}
\end{figure}

\subsubsection{Environmental classification}\label{envcl}

Figure~\ref{subsam} presents the basic properties of our sample galaxies, including stellar mass as a function of redshift and the phase-space distribution of cluster members. Here, $R_{200}$ and $\sigma_{\textrm{cl}}$ denote the virial radius and velocity dispersion of each cluster, respectively; $R$ is the projected distance of a galaxy from its host cluster centre, and $V_{\textrm{los}}$ is the galaxy's line-of-sight velocity relative to the cluster \citep[][and M.~S.~Owers et al. in preparation]{biv17,owe17}.
Referring to the cosmological hydrodynamic N-body simulations of \citet{rhe17}, we subdivided the cluster environment into the following three zones based on the projected phase-space diagram:
\begin{itemize}
 \item Cluster-centre: Region E in Figure~6 of \citet{rhe17}. More than half of the galaxies here are expected to be ancient infallers, and more than $20\%$ to be intermediate infallers.
 \item Cluster-intermediate: Broadly encompasses regions B, C, and D in Figure~6 of \citet{rhe17}. Roughly half of the galaxies are expected to be intermediate + ancient infallers, while the other half first + recent infallers and interlopers.
 \item Cluster-outskirts: Approximately corresponds to region A in Figure~6 of \citet{rhe17}. More than half of the galaxies are expected to be interlopers, and more than $30\%$ to be first infallers.
\end{itemize}

Galaxies that do not fall into any of the three zones above were further divided into group members and field galaxies. Group members were identified by matching against the Two-degree Field Galaxy Redshift Survey Percolation-Inferred Galaxy Group Catalogue \citep{eke04} and the GAMA Galaxy Group Catalogue \citep{rob11} (M.~S.~Owers et al. in preparation), and all unmatched galaxies were classified as field galaxies.

In this way, we subdivided the galaxy environment into five types: \emph{cluster-centre}, \emph{cluster-intermediate}, \emph{cluster-outskirts}, \emph{group}, and the \emph{field}. It should be noted, however, that this classification carries an inherent limitation in that it relies on the projected phase-space distribution. Galaxies in the cluster-centre are not always ancient infallers, while those in the cluster-outskirts may still include ancient infallers, albeit with low probability. Nevertheless, the cluster-centre can be regarded, in a statistical sense, as being dominated by galaxies accreted at early epochs, while the cluster-outskirts can be considered to broadly trace the cluster infall regions.

Although the stellar masses of the full sample mostly span the range $10^{7} - 10^{12}$ {\msol}, as shown in Figure~\ref{subsam}(a), our cluster galaxies are largely confined to masses above $10^{9.5}$ {\msol} (open circles in Figure~\ref{subsam}(a)), due to the target selection of the Hector Galaxy Survey rather than an intrinsic effect. We therefore restrict our analysis to galaxies with stellar masses above $10^{9.5}$ {\msol} to ensure a consistent comparison across environments.

\section{METHODS}\label{method}

\subsection{Elliptical Binning}\label{binning}

When investigating stellar population gradients using spectroscopy, one of the main practical challenges is securing a sufficient S/N. Since the reliability of mean stellar population parameters estimated via full spectral fitting strongly depends on the S/N of the input spectra \citep[e.g.][]{lee23}, an appropriate binning scheme is required, particularly in the outer regions of galaxies, where the S/N is often too low without binning. 

In this work, each data cube is divided into two radial bins---an inner region ($R \leq R_e$) and an outer region ($R_e < R \leq 2R_e$)\footnote{Throughout this paper, the terms `inner' and `outer' always refer to the regions within and beyond $R_e$ of \emph{individual galaxies}, whereas the \emph{cluster environment} is distinguished as `centre', `intermediate', and `outskirts', as defined in Section~\ref{envcl}.}---using structural parameters such as ellipticity, position angle, and effective radius, as shown in Figure~\ref{fitting}.
For SAMI galaxies, these parameters were taken from the official SAMI catalogues, as mentioned in Section~\ref{sami}, while for Hector galaxies, they were taken from the internal Hector photometric catalogue shared within the collaboration (M. Beom et al., in preparation).
For Hector galaxies, the elliptical photometry was performed with \texttt{photutils} \citep{bra25} on MGE models generated using \texttt{MGEfit} \citep{ems94,cap02}, in a manner similar to that used for SAMI galaxies. The MGE models were constructed using $g$-, $r$-, $i$-, and $z$-band images from DESI Legacy Imaging Surveys Data Release 10, and $R_e$ was measured in the r band. The $k$-correction and stellar mass estimates were derived using \texttt{kcorrect} \citep{bla07}.
Throughout this paper, \emph{stellar population gradient} ($\Delta$log(age/yr) or $\Delta$[M/H]) refers to the outer-region value minus the inner-region value.

Our radial binning scheme is relatively coarse compared to those adopted in recent studies of stellar population gradients using IFS data \citep[e.g.][]{fer19,oya19,par21,yoo23}. While finer radial binning allows us to probe detailed radial profiles beyond a simple linear slope, it leads to a rapid decrease in S/N towards the outer regions, which substantially degrades the reliability of the derived stellar population parameters. To overcome S/N limitations, studies adopting fine radial binning generally rely on statistical combinations of multiple galaxies, either by summarising individual gradients through mean or median statistics, or by stacking spectra from galaxies with similar global properties to derive a single representative gradient.
These approaches are useful for suppressing galaxy-to-galaxy variations and identifying overall trends, but they may also introduce biases when the individual properties of the grouped galaxies are substantially different.

In addition, the finite PSF of the Hector and SAMI observations, with a typical FWHM of order a few arcseconds, causes light from the inner and outer regions to be partially mixed, especially for the more compact systems in our sample. PSF smearing generally acts to flatten intrinsic radial gradients in age and metallicity, so the inner–outer differences that we measure should be regarded as lower limits to the true underlying gradients. A more detailed treatment with finer radial binning and explicit PSF modelling or deconvolution will be possible once deeper data are available.

To assess the potential impact of PSF smearing on the measurement of stellar population gradients, we first examined the size distributions of the elliptical galaxies in our sample. As shown in Figure~\ref{redist}, a non-negligible fraction of galaxies in both Hector and SAMI have effective radii smaller than the PSF FWHM. This tendency is particularly pronounced among lower-mass galaxies, which also tend to have smaller angular sizes.
To roughly estimate the impact of PSF smearing as a function of galaxy size, we constructed a simple toy model in which artificial elliptical galaxies with S{\'e}rsic profiles were assigned intrinsic physical-property gradients and convolved with a Gaussian PSF (FWHM = $2''$). We then examined how the measured gradients changed across a range of galaxy sizes (effective semi-major axis lengths), S{\'e}rsic indices, and axis ratios (Figure~\ref{smear}). Overall, the smearing effect becomes stronger for galaxies with smaller angular sizes, higher S{\'e}rsic indices, and lower axis ratios.

In practice, accurately correcting for PSF smearing is challenging because of various complications, such as variations in PSF size between observations and radial variations in galaxy axis ratios. Furthermore, such a correction could inadvertently amplify weak gradients, potentially leading to misleading results. On the other hand, imposing a strict size cut (e.g. an effective radius larger than 5 arcsec) to retain only galaxies relatively unaffected by smearing would leave us with an impractically small sample. We therefore adopt a minimum effective radius of 2 arcsec, corresponding to the PSF FWHM of both Hector and SAMI. Although this is a relatively lenient criterion for mitigating PSF smearing, as discussed above, smearing generally acts to flatten gradients rather than enhance them. Therefore, any stellar population gradients detected in this sample are likely to be intrinsically stronger, regardless of their sign. Later in this paper, we will briefly examine how the results change when different size cuts are applied.

In this work, we prioritise securing a minimum level of reliability for measurements in individual galaxies. We therefore limit the number of radial bins to two per galaxy and instead maximise the S/N within each bin. We adopt a minimum S/N threshold of 20, at which the statistical uncertainties in the total mass-weighted mean stellar age (log(age/yr)) and metallicity ([M/H]) are expected to be below 0.25 dex under the SAMI-based instrumental configuration, based on statistical input-output residuals from mock spectral fitting \citep{lee23}.
In addition, in order to ensure that the summed spectrum of the outer region genuinely represents the properties of that region, we excluded galaxies for which the IFS fibre bundle covered less than $80\%$ of the outer-region area.

\begin{figure*}
\centering
\includegraphics[width=2\columnwidth]{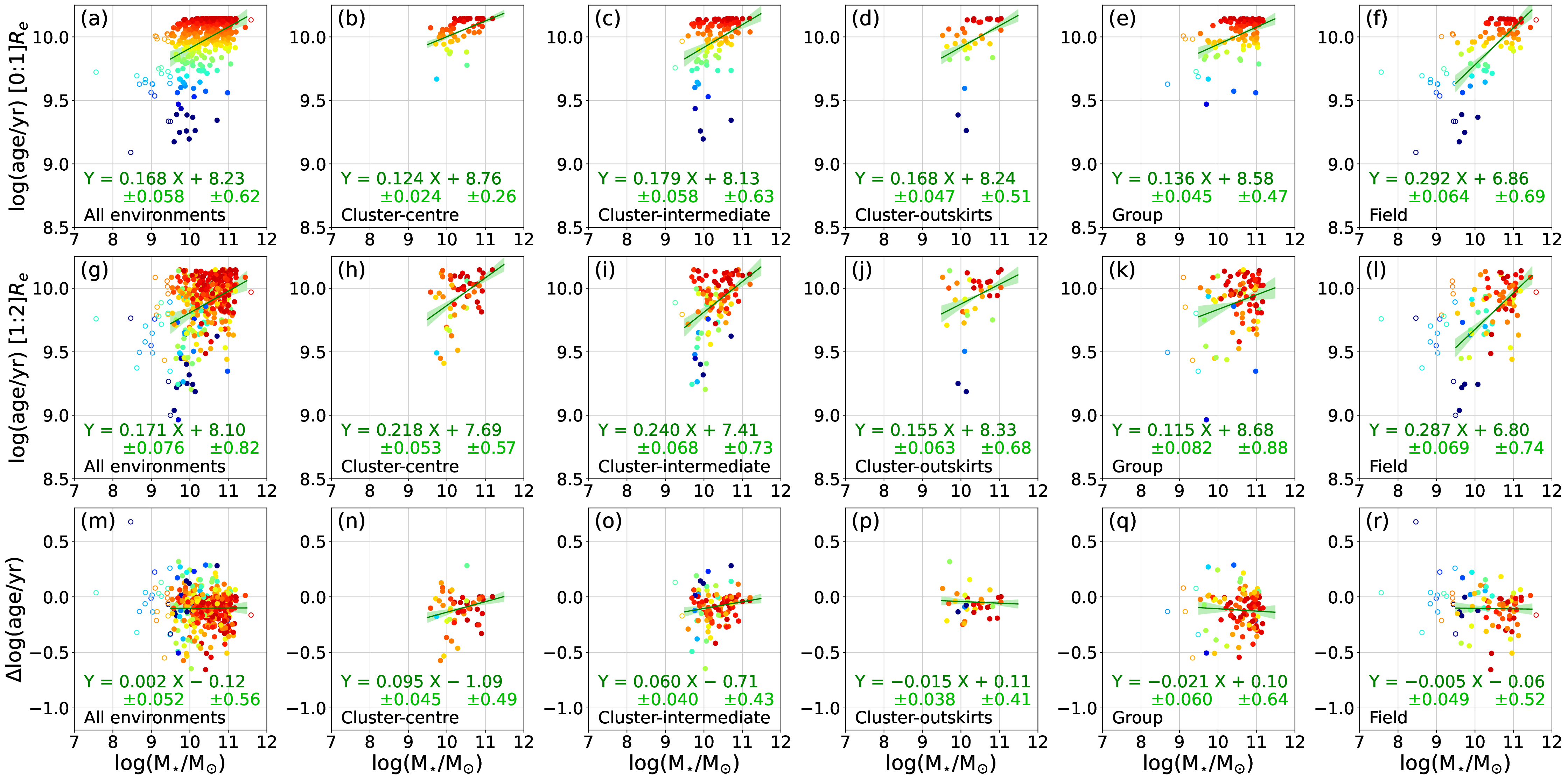}
\caption{Mass--age relations (MARs) of Hector + SAMI elliptical galaxies with S/N $\geq 20$, an effective radius of at least $2.0''$, and fibre bundle coverage of at least $80\%$ for the outer region under various conditions. Top panels: MARs for the inner regions ($R \leq R_e$). Middle panels: MARs for the outer regions ($R_e < R \leq 2 R_e$). Bottom panels: Age gradients (outer-region age $-$ inner-region age) as a function of stellar mass. Different columns correspond to different environments---namely, from left to right, all galaxies, cluster-centre, cluster-intermediate, cluster-outskirts, group, and field galaxies. The symbol colour represents log(age/yr) in the inner region. Linear regressions are performed while explicitly accounting for differences in the stellar-mass distributions among the subsamples in order to minimise potential biases (see Section~\ref{mpr}). In each panel, the best-fit linear relation and the bootstrap uncertainties of the coefficients are indicated. Ellipticals with stellar masses below $10^{9.5}$ {\msol} or above $10^{11.5}$ {\msol} are shown as open symbols, which were not included in the linear regression. The shaded region denotes the bootstrap uncertainty of the fitted slope, anchored at {\logm} = 10.5. \label{mar}}
\end{figure*}

\begin{figure*}
\centering
\includegraphics[width=2\columnwidth]{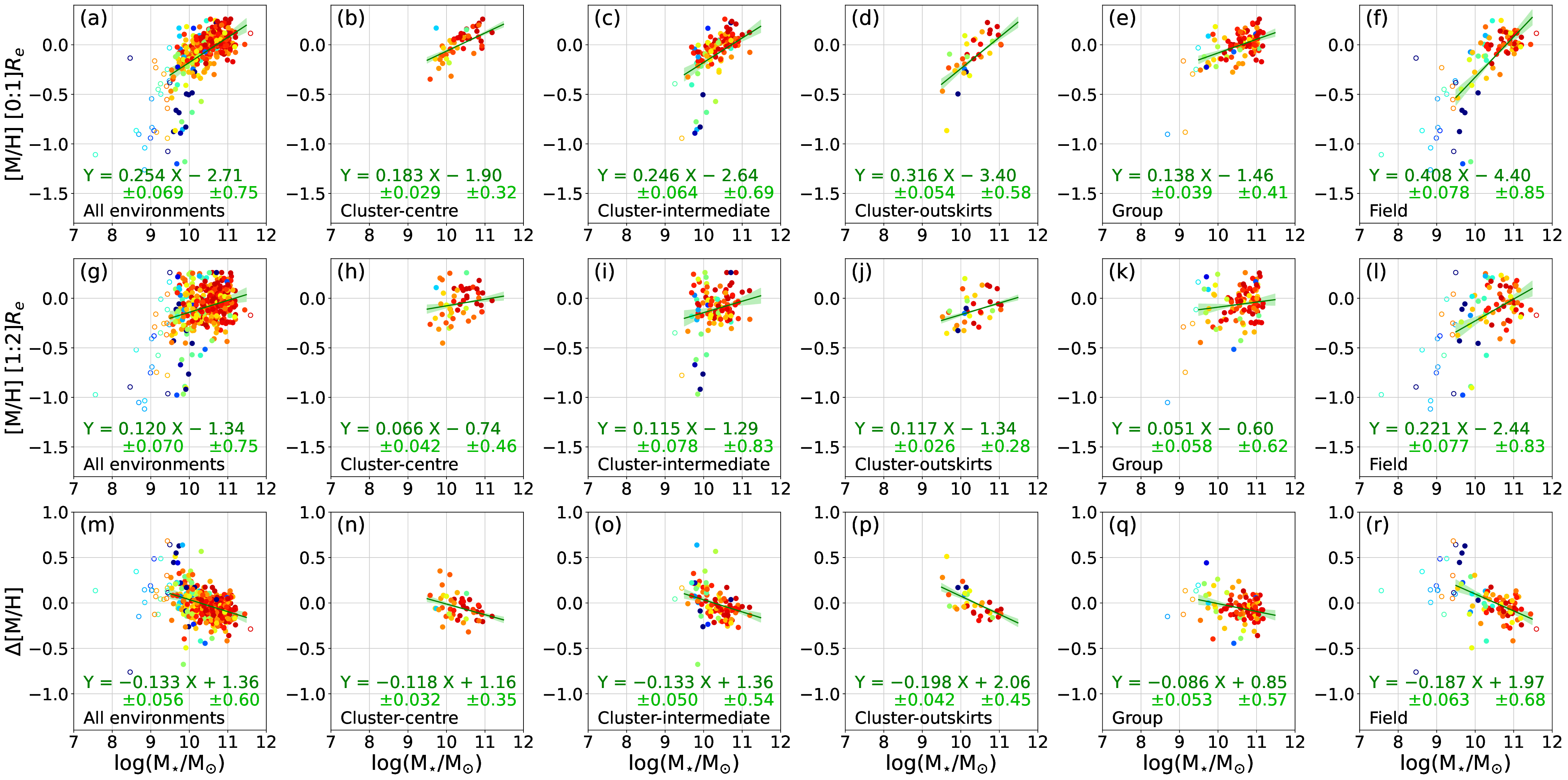}
\caption{Mass--metallicity relations (MZRs) of Hector + SAMI elliptical galaxies with S/N $\geq 20$, an effective radius of at least $2.0''$, and fibre bundle coverage of at least $80\%$ for the outer region.
Except for replacing MARs with MZRs, the format of this figure is identical to that of Figure \ref{mar}. The symbol colour indicates log(age/yr) in the inner region, rather than [M/H]. \label{mzr}}
\end{figure*}

\subsection{Full Spectral Fitting}

We performed full spectral fitting using the Penalized PiXel-Fitting package \citep[\texttt{pPXF};][]{cap04,cap17,cap22}, adopting the sMILES simple stellar population models \citep{kno23}. The sMILES models are based on the Medium resolution Isaac Newton Telescope Library of Empirical Spectra \citep[MILES;][]{vaz10} and include variable [$\alpha$/Fe] abundances. They adopt two sets of theoretical isochrones from \citet{pie04,pie06}.
Among the available initial mass function (IMF) options, we adopt the revised Kroupa IMF \citep{kro01}.
The template grid spans ages of 0.063 -- 15.85 Gyr and metallicities of [M/H] = $-1.71$, $-1.31$, $-0.71$, $-0.40$, 0.00, and $+0.22$.

The \texttt{pPXF} fitting procedure is summarised as follows:
\begin{itemize}
\item[(1)] An initial run with arbitrary initial guesses for the velocity, velocity dispersion, the Gauss-Hermite moments (h3 and h4), and noise.
\item[(2)] A second run using more realistic initial guesses based on the results of the first run.
\item[(3)] A third run applying the bad-pixel mask derived from the second run, with the kinematic parameters left free and the degree of the additive Legendre polynomial used to correct the template continuum (\texttt{pPXF} \emph{degree} parameter) set to 10.
\item[(4)] A final run in which the kinematics are fixed to the values obtained in the third run, with \emph{degree} = $-1$ and the \texttt{pPXF} \emph{dust} parameter enabled. This allows for the estimation of dust attenuation assuming the law of \citet{cal00}. No Legendre polynomial, neither additive (\emph{degree}) nor multiplicative (\emph{mdegree}), is applied in this step.
\end{itemize}

At each wavelength, we estimated the noise as the standard deviation of the residuals---defined as the observed spectrum minus the best-fit model---within a $\pm10$ {\AA} window. The S/N as a function of wavelength was then obtained by dividing the flux at each wavelength by this noise estimate. Finally, we adopted the median S/N over the full wavelength range as the representative S/N of the spectrum, which was used to apply the S/N cut in the sample selection.

In the final run, it is also common to apply multiplicative Legendre polynomials instead of using the \emph{dust} keyword in \texttt{pPXF}. As reported by \citet{lee24}, both approaches have their respective advantages and drawbacks; however, in this work, we adopt the use of the \emph{dust} keyword, which is considered to provide a reasonable level of reliability for both age and metallicity estimates.
Throughout the \texttt{pPXF} fitting, no regularisation is applied (\emph{regul} = 0), and nebular emission lines (8 Balmer lines + 2 helium lines + 9 forbidden lines) are included in the fits. While the ratios among the Balmer lines are left free, the [O II] and [S II] doublet ratios are constrained by atomic physics.
The resulting fits yield mass-weighted mean stellar age (log(age/yr); averaged in log-space) and metallicity ([M/H]) for each spectrum, where the `mass' refers to the stellar mass remaining at the observed epoch after accounting for mass loss due to stellar evolution.

All input spectra were convolved to match the spectral resolution of the AAOmega blue arm (2.55 {\AA}). While the AAOmega red-arm spectra (1.52 {\AA}) and the Spector spectra (1.40 {\AA} for the blue arm and 1.20 {\AA} for the red arm) have intrinsically higher spectral resolutions, a uniform resolution is required for consistent analysis across all galaxies. Furthermore, given that the adopted SSP models have a spectral resolution of 2.51 {\AA}, there is no advantage in retaining higher-resolution input spectra, making 2.55 {\AA} an appropriate choice.

It is worth noting that AAOmega and Spector differ not only in spectral resolution but also in their instrumental characteristics. In particular, unlike AAOmega, Spector does not exhibit a wavelength gap between the blue- and red-arm spectra. This difference could raise concerns about its potential impact on full spectral fitting when data from both instruments are used together. However, tests using mock spectra presented in \citet{lee23} showed that the presence of the wavelength gap in AAOmega spectra has a negligible effect on the derived stellar population parameters. Therefore, after matching the spectral resolution, the remaining instrumental differences between the two spectrographs are unlikely to significantly affect the results of this study.

\section{RESULTS}\label{result}

\subsection{Stellar Populations as a Function of Stellar Mass}\label{mpr}

Stellar populations in galaxies are known to depend strongly on stellar mass \citep[e.g.][]{san78,kod97,gal06,noe07,guo15}, making the total stellar mass an indispensable control parameter in stellar population studies.
Although some recent studies suggest that velocity dispersion, rather than stellar mass, may be the more fundamental quantity governing galaxy properties, including stellar populations \citep[e.g.][]{cap06,gra09,mcd15}, we do not pursue this question in depth here. However, a simple comparison confirms that, at least for our data, stellar mass and velocity dispersion show no notable difference in the strength of their correlations with stellar population properties.
Figure~\ref{mar} presents the mass--age relations (hereafter MARs) in various environments, along with the corresponding age gradients as a function of stellar mass.

As extensively reported in previous studies \citep[e.g.][]{cow96,nel05,tho05,iba16,pac16,woo17,pet21,jeg24}, the mean stellar ages of galaxies tend to increase with stellar mass, not only in the inner regions but also in the outer regions, regardless of environment.
However, it has long been recognised that the relation between galaxy stellar mass and stellar population properties is not linear across the full mass range \citep[e.g.][]{gal05,pan08}. As a result, a direct comparison of slopes fitted to subsamples with different underlying stellar mass distributions can be biased, since each subsample may effectively probe a different segment of the intrinsically curved relation.
Therefore, to enable a fair comparison among environments with different stellar mass distributions, we estimated the MAR slopes\footnote{In this paper, the `slope' is used exclusively for the correlations \emph{across different galaxies}, while the radial variation of stellar populations \emph{within an individual galaxy} is always referred to as `gradient'.} following the procedure outlined below:
\begin{itemize}
  \item[(1)] Divide the given sample into four subsamples according to their stellar masses: {{\logm}} = [9.5:10.0), [10.0:10.5), [10.5:11.0) and [11.0:11.5).
  \item[(2)] Randomly draw ten galaxies with replacement from each subsample, resulting in a total of 40 galaxies.
  \item[(3)] Perform a linear regression on the 40 galaxies.
  \item[(4)] Repeat steps (2) and (3) 10,000 times, and estimate the mean and standard deviation of the resulting slope and intercept distributions.
\end{itemize}
The lowest stellar mass bin starts at $10^{9.5}$ {\msol}, since galaxies below this mass are rare in the cluster environments.
The resulting linear regression fits and their uncertainties are shown in each panel of Figure~\ref{mar}. This methodology is also applied to the mass--metallicity relations (hereafter MZRs) in Figure~\ref{mzr}.

In the inner regions (top panels of Figure~\ref{mar}), the MAR slopes tend to become progressively steeper from the cluster-centre ($0.124\pm0.024$), through the groups ($0.136\pm0.045$), cluster-intermediate ($0.179\pm0.058$) and cluster-outskirts ($0.168\pm0.047$), to the field ($0.292\pm0.064$).
This trend arises from the fact that none of the low-mass ellipticals ($9.5 \leq$ {\logm} $<10.0$) in the cluster-centre have ages younger than $10^{9.5}$ yr. This is an expected result, as numerous studies have reported that low-mass galaxies in dense environments, such as cluster centres, may suffer rapid quenching (e.g. through ram-pressure stripping, harassment, and interactions with the cluster potential) and consequently tend to be older than those in sparse environments \citep[e.g.][]{dre80,pen12,wet13,blu16,dar16,kaw17,fol18}.
The distribution of age gradients (bottom panels of Figure~\ref{mar}) is slightly skewed toward negative values overall, indicating that the outer regions of these elliptical galaxies are, on average, marginally younger than the inner regions. Examining the variation in age gradient with stellar mass, we find a weak tendency for the gradient to approach zero with increasing mass in the cluster-centre and cluster-intermediate, whereas no clear trend is evident in the other environments. However, the substantial statistical uncertainties make it difficult to draw firm conclusions about environmental dependence of age gradients from this result alone.

Figure~\ref{mzr} shows the MZRs in the same format as Figure~\ref{mar}. 
In the inner regions (top panels of Figure~\ref{mzr}), the MZR slope becomes progressively steeper from the cluster-centre ($0.183\pm0.029$) towards the cluster-intermediate ($0.246\pm0.064$) and the cluster-outskirts ($0.316\pm0.054$). This trend can be attributed to the absence of low-mass ellipticals with [M/H] below $-0.5$ in the cluster-centre. The MZR slope in groups ($0.138\pm0.039$) is even shallower than that in the cluster-centre, whereas the field exhibits the steepest slope ($0.408\pm0.078$).
In all environments, the distribution of metallicity gradients tends to be skewed toward positive values for low-mass ellipticals and toward negative values for massive ellipticals (bottom panels of Figure~\ref{mzr}). 
The variation in metallicity gradient with stellar mass is much more statistically significant than that in age gradient. Even in the groups, where the trend is weakest, the slope is $-0.086\pm0.053$, reaching $-0.198\pm0.042$ in the cluster-outskirts, where the trend is most pronounced. We revisit this feature in the next section using a different statistical approach.

\begin{figure*}
\centering
\includegraphics[width=2\columnwidth]{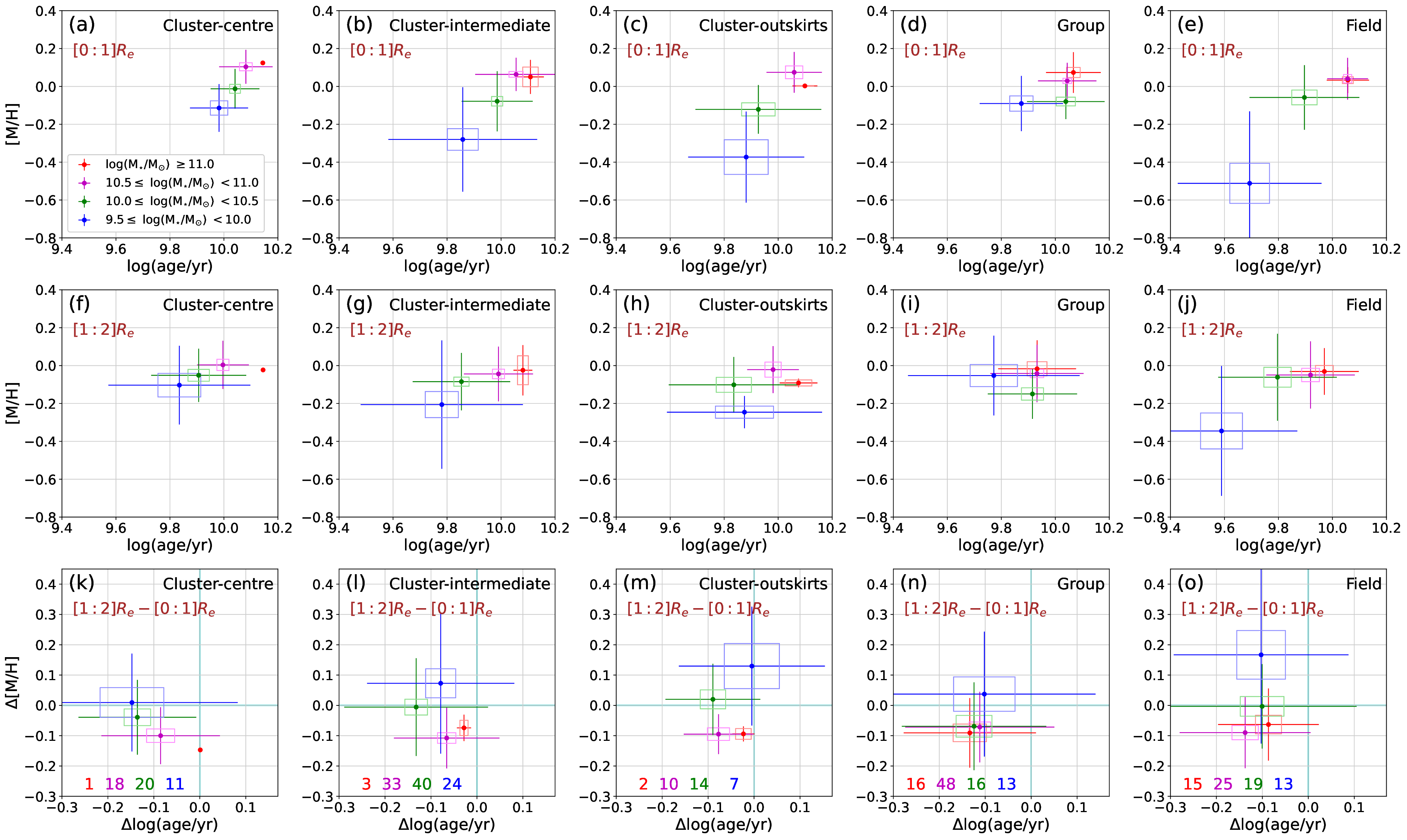}
\caption{Means (points) and standard deviations (error bars) of stellar ages and metallicities for subsamples divided by stellar-mass range (indicated by different symbol colours) and environment (shown in different columns). Top panels: Inner regions ($R \leq R_e$). Middle panels: Outer regions ($R_e < R \leq 2 R_e$). Bottom panels: Gradients (outer $-$ inner). Different columns correspond to different environments---cluster-centre, cluster-intermediate, cluster-outskirts, group, and field galaxies, from left to right. The rectangle surrounding each point denotes the bootstrap uncertainty of the mean value. The size of each subsample is indicated in the bottom panels.\label{agemet1}}
\end{figure*}

\begin{figure*}
\centering
\includegraphics[width=1.8\columnwidth]{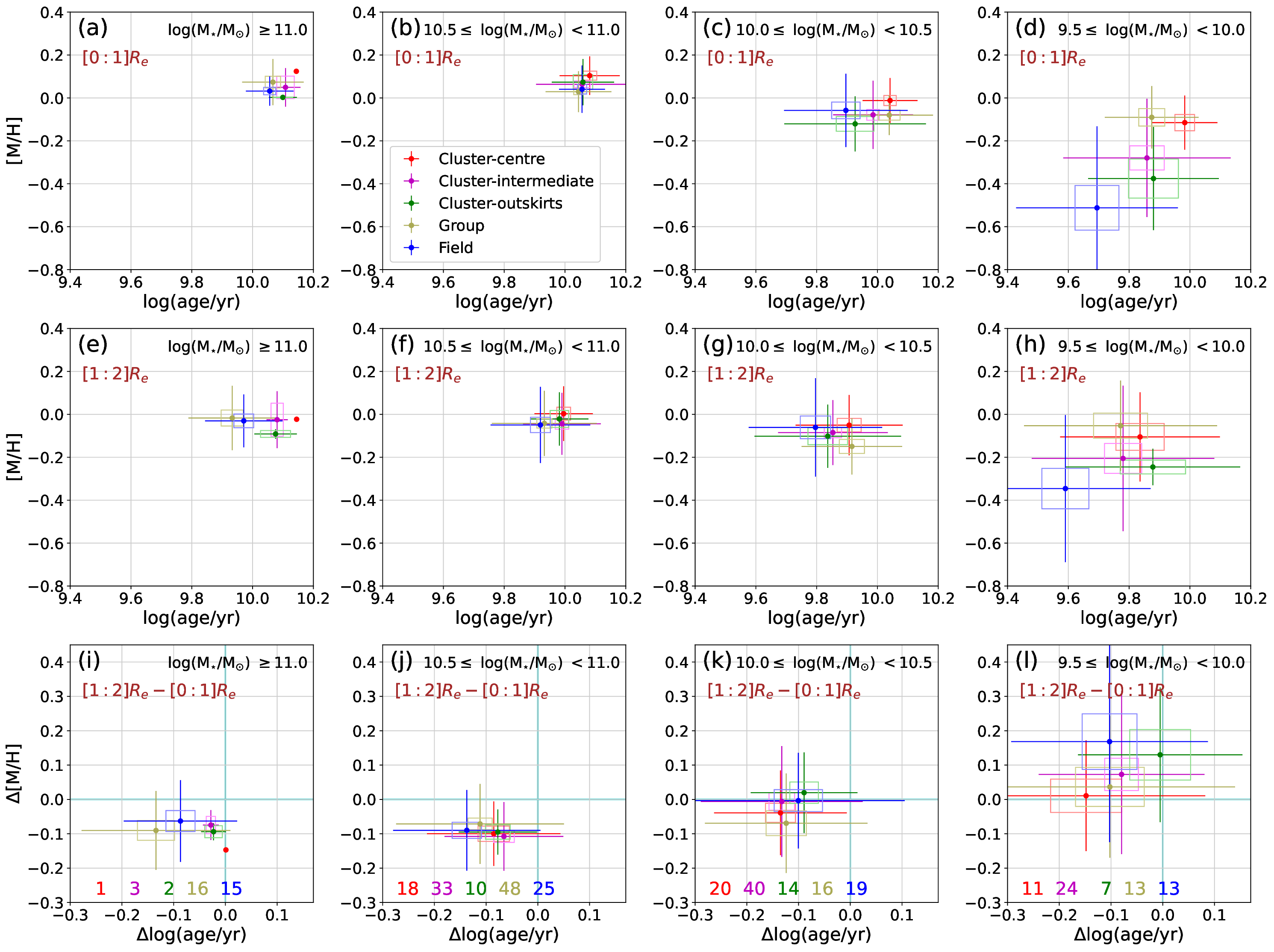}
\caption{Means (points) and standard deviations (error bars) of stellar ages and metallicities for subsamples divided by stellar-mass range (shown in different columns) and environment (indicated by different symbol colours). This figure is identical to Figure \ref{agemet1}, except that the roles of stellar-mass range and environment are interchanged.\label{agemet2}}
\end{figure*}

\begin{figure*}
\centering
\includegraphics[width=1.6\columnwidth]{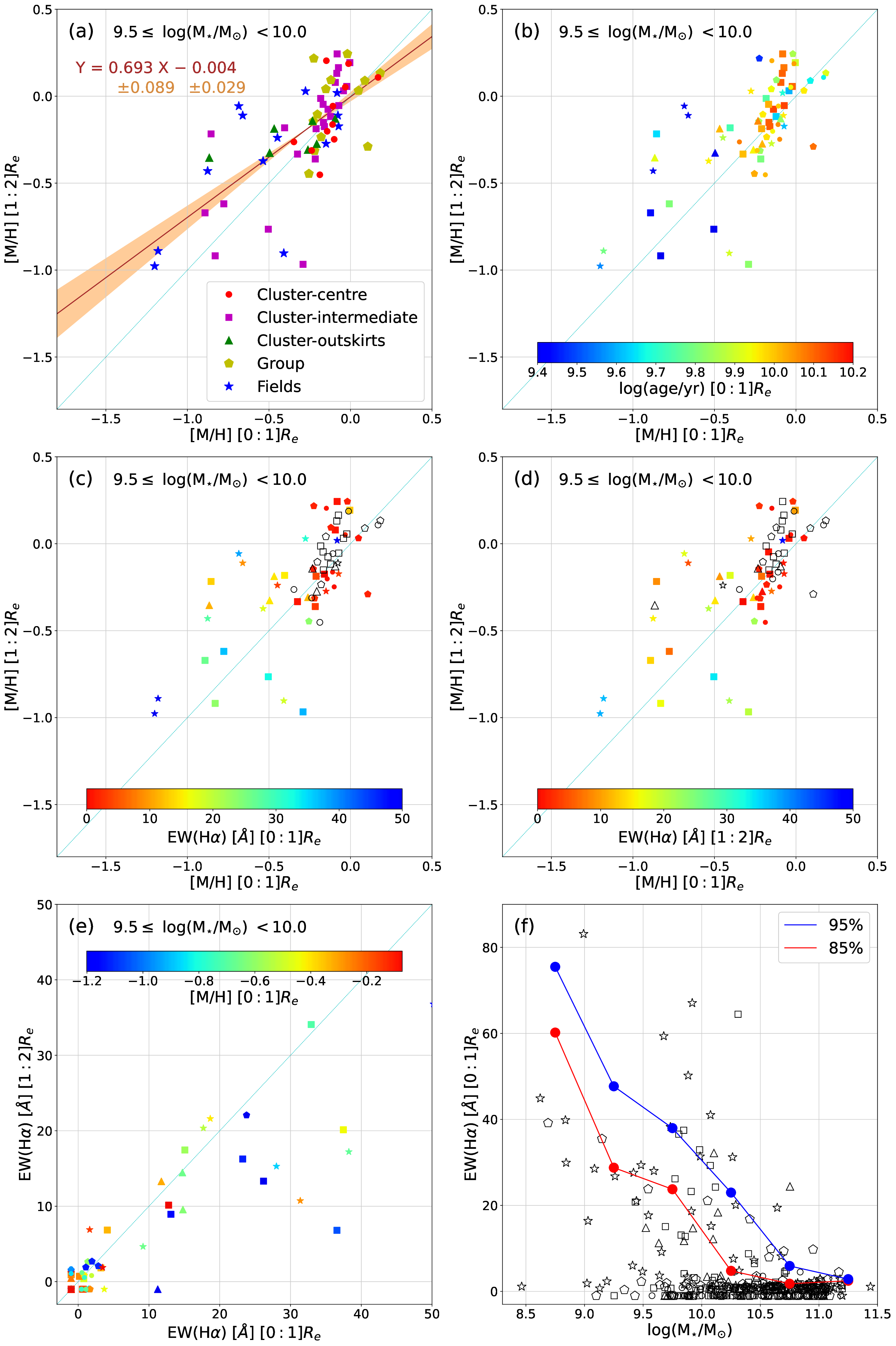}
\caption{(a) Metallicity in the inner versus outer regions of low-mass ($9.5\leq$ {{\logm}} $< 10.0$) elliptical galaxies. Different environments are represented by different symbols. The best-fit linear regression (brown line) and the sampling uncertainty of its slope (shaded region) are shown. The cyan line represents the one-to-one line. (b) Same as panel (a), except that the symbol colours encode log(age/yr) in the inner region of each galaxy, as in Figures \ref{mar} and \ref{mzr}. (c) Same as panel (a), except that the symbol colours encode the H$\alpha$ equivalent width in the inner region of each galaxy. Galaxies with S/N $< 3$ in the H$\alpha$ emission line are shown without colour coding. (d) Same as panel (c), except that the symbol colours encode the H$\alpha$ equivalent width in the outer region of each galaxy. (e) H$\alpha$ equivalent width (EW(H$\alpha$)) in the inner versus outer regions of low-mass ($9.5\leq$ {{\logm}} $< 10.0$) ellipticals. The symbol colours encode [M/H] in the inner region of each galaxy. Ellipticals with S/N $< 3$ in the H$\alpha$ emission line are assigned EW(H$\alpha$) $= -1$. (f) Distribution of H$\alpha$ equivalent width as a function of stellar mass. The $95\%$ (blue) and $85\%$ (red) percentile ranges of the H$\alpha$ equivalent width distribution in each stellar mass bin are shown. \label{lowmass}}
\end{figure*}

\begin{figure*}
\centering
\includegraphics[width=1.95\columnwidth]{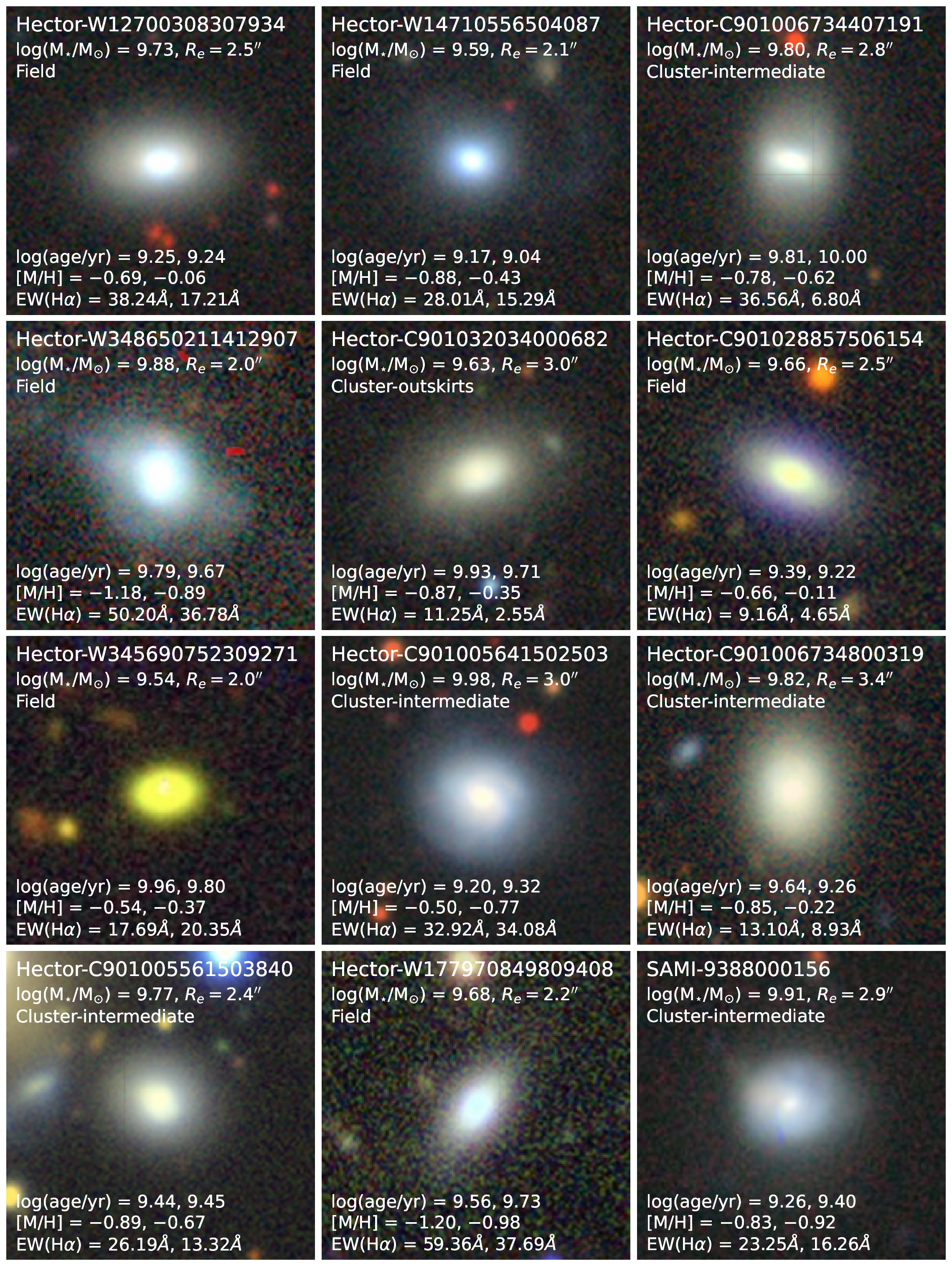}
\caption{Colour-composite images of the twelve low-mass elliptical galaxies with the lowest inner-region metallicities ($9.5\leq$ {{\logm}} $< 10.0$ and [M/H] $< -0.5$), retrieved from the DESI Legacy Imaging Surveys. North is up and west is to the right, and each image covers a field of view of $30'' \times 30''$. The stellar mass, effective radius, environment, mean stellar ages, mean stellar metallicities, and H$\alpha$ equivalent widths are indicated for each galaxy; the latter three parameters are listed in the order of inner region, outer region.
\label{lowmet}}
\end{figure*}

\subsection{Age-Metallicity Statistics for Subsamples}\label{stat}

For a more systematic comparison, Figures~\ref{agemet1} and \ref{agemet2} present statistics for the mean stellar ages and metallicities for subsamples with controlled stellar mass ranges and environments. Table~\ref{subsamsize} lists the sizes of the individual subsamples. The mean values, their bootstrap uncertainties, and standard deviations for each subsample are listed in Table~\ref{agetab} for age and Table~\ref{mettab} for metallicity.
As our sample contains only one elliptical galaxy with a stellar mass above $10^{11}$ {\msol} in the cluster-centre, the bootstrap uncertainty and standard deviation for this subsample are not available (N/A).
In Figure~\ref{agemet1}, each panel compares the age and metallicity statistics of subsamples divided by stellar-mass range within a specific environment. The error bars show the standard deviation of each subsample, while the rectangles represent the bootstrap uncertainty of the subsample mean values, serving as a useful metric for comparing how statistically significant the differences between the mean values of different subsamples are.
Figure~\ref{agemet2} shows the same data as Figure~\ref{agemet1}, but with the roles of stellar-mass range and environment interchanged, offering a complementary perspective.

In Figure~\ref{agemet1}, mass-dependent stellar population differences in elliptical galaxies---particularly in their inner regions---are more pronounced in the cluster-outskirts and the field (panels (c) and (e)) than in the cluster-centre and the group (panels (a) and (d)). This is consistent with the previously presented result that the slopes of the MAR and MZR were steeper in the cluster-outskirts and the field. Meanwhile, in Figure~\ref{agemet2}, it can be seen that the differences in stellar populations of elliptical galaxies as a function of environment are much more pronounced in low-mass ellipticals ($9.5 \leq$ {\logm} $<10.0$; panel (d)) than in more massive ellipticals (panel (a)). 
Below, we examine several noteworthy results on the stellar populations and population gradients of elliptical galaxies emerging from these comparisons.
Hereafter, in the stellar population statistics presented in the format $[A \pm B] \pm C$, $A$ denotes the mean value, $B$ denotes the bootstrap uncertainty of the mean, and $C$ denotes the standard deviation, as in Tables~\ref{agetab} and \ref{mettab}.

The first point to note is how the distribution of metallicity gradients varies with stellar mass. 
In all environments, massive elliptical galaxies exhibit steep negative metallicity gradients, and the gradients generally become flatter, or even turn positive, towards lower stellar masses, albeit with minor reversals within the uncertainties in some environments. For instance, in the group environment, where the sample size is sufficiently large (panel (n) of Figure~\ref{agemet1}), the most massive ellipticals ({\logm} $\geq 11.0$) show a mean metallicity gradient of $[-0.091\pm0.029]\pm0.115$, while the three lower-mass bins yield $[-0.072\pm0.017]\pm0.117$, $[-0.069\pm0.036]\pm0.145$, and $[0.037\pm0.057]\pm0.206$, respectively.
Since flat or positive metallicity gradients are thought to be mainly associated with merging events \citep[e.g.][]{kob04,dim09,ibr25}, the progressive trend seen in panels (j), (k), and (l) of Figure~\ref{agemet2} indicates that less massive ellipticals may be more susceptible to environmental disturbances, consistent with a number of previous studies \citep[e.g.][]{pen10,woo13,kaw17,dav19,nan26}.

A further point is that the distribution of metallicity gradients for the most massive ellipticals ({\logm} $\geq 11.0$; panel (i) in Figure~\ref{agemet2}) is not markedly different from that of ellipticals with $10.5 \leq$ {\logm} $<11.0$, and if anything extends slightly towards less negative values; for example, in the field, $[-0.063\pm0.030]\pm0.119$ for {\logm} $\geq 11.0$ and $[-0.090\pm0.023]\pm0.117$ for $10.5 \leq$ {\logm} $<11.0$.
This feature might be related to previous findings that very massive early-type galaxies---particularly brightest cluster galaxies (BCGs)---often deviate from the canonical picture, exhibiting younger stellar populations and structural peculiarities suggestive of recent accretion or merging events \citep{von07,lou09,lab14}. 
However, it should be noted that the cluster-centre and group environments tend to conform to the canonical trend (panels (k) and (n) in Figure~\ref{agemet1}), whereas it is rather the other environments that deviate from it (panels (l) and (o)). Therefore, the trend seen in the most massive elliptical galaxies in our results, which is not even statistically significant, cannot be attributed to BCGs or brightest group galaxies.

Comparing the stellar population gradients of the most massive ellipticals across different environments (panel (i) of Figure~\ref{agemet2}) reveals another potential trend: the one in the cluster-centre (red symbol) exhibits a flat age gradient ($[0.001]$) alongside a steep negative metallicity gradient ($[-0.147]$), whereas those in the field (blue symbol) show more negative age gradients ($[-0.087\pm0.028]\pm0.110$) but less negative metallicity gradients ($[-0.063\pm0.030]\pm0.119$). Although this contrast is not statistically meaningful given the small sample, it hints at the possibility that massive ellipticals followed distinct evolutionary pathways---for example, differences in merging history---depending on their environment.
The most massive ellipticals in the cluster-intermediate, cluster-outskirts, and group environments display broadly intermediate metallicity gradients.
The low-mass ellipticals ($9.5\leq$ {\logm} $<10.0$; panel (l) of Figure~\ref{agemet2}) show a similar environmental contrast in metallicity gradients: $[0.009\pm0.049]\pm0.161$ at the cluster-centre, compared with $[0.167\pm0.080]\pm0.293$ in the field, although the difference is not statistically significant given the large uncertainties. This may nonetheless point to environment-dependent evolutionary processes in the low-mass bin as well. However, these processes are not necessarily the same as those inferred for the most massive ellipticals, since low-mass ellipticals in all environments have flat or positive metallicity gradients on average, whereas the most massive ellipticals typically have negative gradients.

Another notable feature is that low-mass ellipticals in the stellar mass range of $9.5 \leq$ {\logm} $< 10.0$ exhibit a gradual decrease in inner-region [M/H] from the cluster-centre ($[-0.114\pm0.038]\pm0.126$) toward the cluster-outskirts ($[-0.373\pm0.091]\pm0.240$), as seen in panels (a), (b), and (c) of Figure~\ref{agemet1} (blue symbols). The inner-region [M/H] in the group ($[-0.090\pm0.040]\pm0.146$) also appears to be higher than that in the field ($[-0.512\pm0.106]\pm0.380$). For ellipticals more massive than $10^{10.5}$ {\msol}, no such environmental dependence is seen.
Panel (d) in Figure~\ref{agemet2} provides a clear overview of this trend: low-mass ellipticals tend to have older and more metal-rich inner regions in denser environments such as the cluster-centre or the group. The difference in the mean inner-region [M/H] of low-mass ellipticals between the cluster-centre and the field is significant at the $3.5\sigma$ level.

This result indicates that environmental effects may influence the inner-region stellar populations of elliptical galaxies when their stellar masses are sufficiently low. In contrast, the relatively weak environmental dependence found in the outer regions of low-mass ellipticals may be partly due to a selection effect, as low-mass galaxies with strongly disturbed outer regions are unlikely to be classified as ellipticals through visual inspection.

\begin{table*}
  \centering
  \caption{Sizes of individual subsamples}
  \label{subsamsize}
  \begin{tabular}{crrrrrrrrrrrrrrrrr}
  \hline
  Stellar mass range ({{\logm}}) & \multicolumn{4}{c}{$> 11.0$} & \multicolumn{4}{c}{$10.5 - 11.0$} & \multicolumn{4}{c}{$10.0 - 10.5$} & \multicolumn{4}{c}{$9.5 - 10.0$} & \multicolumn{1}{c}{Total} \\
  \hline
  Cluster-centre & & & 1 & & & & 18 & & & & 20 & & & & 11 & & 50 \\
  Cluster-intermediate & & & 3 & & & & 33 & & & & 40 & & & & 24 & & 100 \\
  Cluster-outskirts & & & 2 & & & & 10 & & & & 14 & & & & 7 & & 33 \\
  Group & & & 16 & & & & 48 & & & & 16 & & & & 13 & & 93 \\
  Field & & & 15 & & & & 25 & & & & 19 & & & & 13 & & 72 \\
  \hline
  Total & & & 37 & & & & 134 & & & & 109 & & & & 68 & & 348 \\
  \hline
  \end{tabular}
\end{table*}  

\begin{table*}
  \centering
  \caption{Summary of mean stellar ages (log(age/yr)) in each subsample, reported as [mean $\pm$ bootstrap uncertainty] $\pm$ standard deviation}
  \label{agetab}
  \begin{tabular}{ccrrrr}
  \hline
  \multicolumn{2}{c}{Stellar mass range ({{\logm}})} & \multicolumn{1}{c}{$> 11.0$} & \multicolumn{1}{c}{$10.5 - 11.0$} & \multicolumn{1}{c}{$10.0 - 10.5$} & \multicolumn{1}{c}{$9.5 - 10.0$} \\
  \hline
  Inner regions & Cluster-centre & $[10.144$ $\pm$ N/A$]$ \hspace*{2pt} $\pm$ N/A \hspace*{3pt} & $[10.081\pm0.024]\pm0.099$ & $[10.041\pm0.020]\pm0.090$ & $[9.982\pm0.032]\pm0.108$ \\
  ($0 - 1R_e$) & Cluster-intermediate & $[10.109\pm0.029]\pm0.050$ & $[10.056\pm0.026]\pm0.152$ & $[9.986\pm0.021]\pm0.132$ & $[9.858\pm0.057]\pm0.276$ \\
  & Cluster-outskirts & $[10.099\pm0.032]\pm0.046$ & $[10.059\pm0.032]\pm0.102$ & $[9.927\pm0.062]\pm0.233$ & $[9.881\pm0.081]\pm0.215$ \\
  & Group & $[10.067\pm0.025]\pm0.101$ & $[10.044\pm0.016]\pm0.108$ & $[10.039\pm0.035]\pm0.144$ & $[9.874\pm0.043]\pm0.154$ \\
  & Field & $[10.057\pm0.020]\pm0.078$ & $[10.056\pm0.015]\pm0.076$ & $[9.896\pm0.047]\pm0.203$ & $[9.693\pm0.073]\pm0.266$ \\
  \hline
  Outer regions & Cluster-centre & $[10.145$ $\pm$ N/A$]$ \hspace*{2pt} $\pm$ N/A \hspace*{3pt} & $[9.996\pm0.022]\pm0.096$ & $[9.906\pm0.040]\pm0.176$ & $[9.835\pm0.079]\pm0.263$ \\
  ($1 - 2R_e$) & Cluster-intermediate & $[10.081\pm0.020]\pm0.035$ & $[9.990\pm0.022]\pm0.128$ & $[9.853\pm0.028]\pm0.181$ & $[9.781\pm0.061]\pm0.300$ \\
  & Cluster-outskirts & $[10.075\pm0.049]\pm0.070$ & $[9.981\pm0.030]\pm0.096$ & $[9.836\pm0.065]\pm0.241$ & $[9.875\pm0.108]\pm0.287$ \\
  & Group & $[9.932\pm0.037]\pm0.144$ & $[9.932\pm0.025]\pm0.173$ & $[9.915\pm0.041]\pm0.165$ & $[9.772\pm0.088]\pm0.318$ \\
  & Field & $[9.970\pm0.033]\pm0.127$ & $[9.919\pm0.033]\pm0.164$ & $[9.797\pm0.051]\pm0.220$ & $[9.589\pm0.078]\pm0.281$ \\
  \hline
  Gradients & Cluster-centre & $[0.001$ $\pm$ N/A$]$ \hspace*{2pt} $\pm$ N/A \hspace*{3pt} & $[-0.085\pm0.031]\pm0.129$ & $[-0.136\pm0.029]\pm0.128$ & $[-0.148\pm0.069]\pm0.230$ \\
  & Cluster-intermediate & $[-0.028\pm0.009]\pm0.015$ & $[-0.066\pm0.020]\pm0.115$ & $[-0.132\pm0.025]\pm0.156$ & $[-0.079\pm0.033]\pm0.160$ \\
  & Cluster-outskirts & $[-0.023\pm0.017]\pm0.024$ & $[-0.077\pm0.024]\pm0.076$ & $[-0.090\pm0.028]\pm0.103$ & $[-0.005\pm0.060]\pm0.159$ \\
  & Group & $[-0.134\pm0.036]\pm0.144$ & $[-0.112\pm0.023]\pm0.162$ & $[-0.124\pm0.039]\pm0.157$ & $[-0.102\pm0.067]\pm0.242$ \\
  & Field & $[-0.087\pm0.028]\pm0.110$ & $[-0.137\pm0.029]\pm0.142$ & $[-0.101\pm0.048]\pm0.206$ & $[-0.103\pm0.053]\pm0.190$ \\
  \hline
  \end{tabular}
\end{table*}

\begin{table*}
  \centering
  \caption{Summary of mean stellar metallicity ([M/H]) in each subsample, reported as [mean $\pm$ bootstrap uncertainty] $\pm$ standard deviation}
  \label{mettab}
  \begin{tabular}{ccrrrr}
  \hline
  \multicolumn{2}{c}{Stellar mass range ({\logm})} & \multicolumn{1}{c}{$> 11.0$} & \multicolumn{1}{c}{$10.5 - 11.0$} & \multicolumn{1}{c}{$10.0 - 10.5$} & \multicolumn{1}{c}{$9.5 - 10.0$} \\
  \hline
  Inner regions & Cluster-centre & $[0.124$ $\pm$ N/A$]$ \hspace*{2pt} $\pm$ N/A \hspace*{3pt} & $[0.104\pm0.021]\pm0.090$ & $[-0.013\pm0.023]\pm0.105$ & $[-0.114\pm0.038]\pm0.126$ \\
  ($0 - 1R_e$) & Cluster-intermediate & $[0.050\pm0.052]\pm0.090$ & $[0.064\pm0.015]\pm0.088$ & $[-0.078\pm0.025]\pm0.159$ & $[-0.280\pm0.057]\pm0.276$ \\
  & Cluster-outskirts & $[0.003\pm0.002]\pm0.003$ & $[0.074\pm0.034]\pm0.108$ & $[-0.121\pm0.035]\pm0.129$ & $[-0.373\pm0.091]\pm0.240$ \\
  & Group & $[0.073\pm0.027]\pm0.107$ & $[0.029\pm0.014]\pm0.095$ & $[-0.080\pm0.023]\pm0.093$ & $[-0.090\pm0.040]\pm0.146$ \\
  & Field & $[0.033\pm0.018]\pm0.068$ & $[0.041\pm0.022]\pm0.110$ & $[-0.058\pm0.039]\pm0.171$ & $[-0.512\pm0.106]\pm0.380$ \\
  \hline
  Outer regions & Cluster-centre & $[-0.023$ $\pm$ N/A$]$ \hspace*{2pt} $\pm$ N/A \hspace*{3pt} & $[0.004\pm0.030]\pm0.127$ & $[-0.051\pm0.031]\pm0.141$ & $[-0.103\pm0.062]\pm0.208$ \\
  ($1 - 2R_e$) & Cluster-intermediate & $[-0.025\pm0.076]\pm0.133$ & $[-0.044\pm0.025]\pm0.144$ & $[-0.085\pm0.024]\pm0.151$ & $[-0.206\pm0.069]\pm0.339$ \\
  & Cluster-outskirts & $[-0.092\pm0.016]\pm0.022$ & $[-0.021\pm0.040]\pm0.124$ & $[-0.102\pm0.039]\pm0.147$ & $[-0.246\pm0.032]\pm0.085$ \\
  & Group & $[-0.017\pm0.037]\pm0.150$ & $[-0.042\pm0.022]\pm0.152$ & $[-0.150\pm0.032]\pm0.131$ & $[-0.053\pm0.058]\pm0.210$ \\
  & Field & $[-0.031\pm0.032]\pm0.123$ & $[-0.050\pm0.035]\pm0.177$ & $[-0.062\pm0.052]\pm0.229$ & $[-0.345\pm0.095]\pm0.343$ \\
  \hline
  Gradients & Cluster-centre & $[-0.147$ $\pm$ N/A$]$ \hspace*{2pt} $\pm$ N/A \hspace*{3pt} & $[-0.100\pm0.022]\pm0.094$ & $[-0.039\pm0.028]\pm0.123$ & $[0.009\pm0.049]\pm0.161$ \\
  & Cluster-intermediate & $[-0.074\pm0.025]\pm0.043$ & $[-0.108\pm0.017]\pm0.100$ & $[-0.006\pm0.026]\pm0.161$ & $[0.073\pm0.048]\pm0.232$ \\
  & Cluster-outskirts & $[-0.094\pm0.018]\pm0.025$ & $[-0.095\pm0.021]\pm0.066$ & $[0.020\pm0.031]\pm0.117$ & $[0.130\pm0.074]\pm0.196$ \\
  & Group & $[-0.091\pm0.029]\pm0.115$ & $[-0.072\pm0.017]\pm0.117$ & $[-0.069\pm0.036]\pm0.145$ & $[0.037\pm0.057]\pm0.206$ \\
  & Field & $[-0.063\pm0.030]\pm0.119$ & $[-0.090\pm0.023]\pm0.117$ & $[-0.003\pm0.032]\pm0.139$ & $[0.167\pm0.080]\pm0.293$ \\
  \hline
  \end{tabular}
\end{table*}

\subsection{Metal-Poor Low-Mass Elliptical Galaxies}\label{lowmetell}

The inner-region [M/H] trend of the low-mass ellipticals in Figures~\ref{agemet1} and \ref{agemet2} merits further examination. While the mean [M/H]\footnote{While [M/H] denotes the mean stellar metallicity of \emph{an individual galaxy}, `mean [M/H]' refers to the average of this quantity \emph{across a sample of galaxies}.} is high and the standard deviation is relatively small in the cluster-centre ($-0.114\pm0.126$) and the group ($-0.090\pm0.146$), the mean [M/H] is low but the standard deviation is large in the cluster-intermediate ($-0.280\pm0.276$), cluster-outskirts ($-0.373\pm0.240$), and the field ($-0.512\pm0.380$).
Such a considerable difference in the standard deviation arises because both metal-rich ([M/H] $\geq -0.5$) and metal-poor ([M/H] $< -0.5$) low-mass ellipticals are present in the cluster-intermediate, cluster-outskirts, and the field, whereas no metal-poor low-mass ellipticals are identified in the cluster-centre and the group, as also seen in Figure~\ref{mzr} (upper panels). In other words, this trend originates from a decreasing fraction of metal-poor systems in denser environments.

In this section, we closely investigate the metal-poor low-mass ellipticals, focusing on clues to their formation histories. Figure~\ref{lowmass} systematically compares the metallicity, age, and H$\alpha$ emission line equivalent width between the inner and outer regions of low-mass ellipticals ($9.5 \leq$ {\logm} $< 10.0$). Several notable features emerge from these plots:
\begin{enumerate}
\item[(1)]{For the ellipticals with [M/H] $< -0.5$ in both inner and outer regions, the inner-region [M/H] tends to be lower than the outer-region [M/H]. This feature is reflected in the slope of the linear regression fit, which is significantly smaller than unity ($0.693\pm0.089$; panel (a)).}
\item[(2)]{Metal-poor ellipticals are generally younger than metal-rich ellipticals (panel (b)).}
\item[(3)]{Metal-poor ellipticals mostly exhibit H$\alpha$ emission (panels (c) and (d)), which may indicate star formation activity, given that the H$\alpha$ equivalent width (EW(H$\alpha$)) is known to be tightly correlated with the specific star formation rate \citep{mar16}.}
\item[(4)]{For the metal-poor ellipticals, the inner-region EW(H$\alpha$) tends to be larger than the outer-region EW(H$\alpha$), indicating that the star formation may be stronger in the inner region than in the outer region (panel (e)).}
\item[(5)]{The number fraction of star-forming ellipticals rapidly decreases with increasing stellar mass; notably, no cluster-centre ellipticals (circles) show discernible EW(H$\alpha$) in any mass range (panel (f)).}
\end{enumerate}

While normal E/S0 galaxies typically exhibit EW(H$\alpha$) below 5 {\AA}, some ellipticals in our sample---mainly those with low metallicity, and particularly those that are less massive or located in low-density environments---show significantly larger EW(H$\alpha$), reaching up to $\sim 80$ {\AA} and comparable to those of normal spiral galaxies \citep[Figure~5 of ][]{ken83}.
These results suggest that metal-poor low-mass ellipticals may have experienced a recent onset of star formation in their inner regions, fuelled by metal-poor gas \citep{chu23}. Such fuelling could arise from pristine gas accretion or from gas-rich mergers. 

One might wonder whether these star-forming low-mass ellipticals are in fact misclassified late-type galaxies. However, as described above, the majority of these galaxies exhibit stronger H$\alpha$ emission in their inner regions than in their outer regions, and not a single case was found in which the outer region showed significantly stronger H$\alpha$ emission than the inner region---a pattern that would be indicative of disc-dominated star formation.
Of course, stronger star formation in the central region does not necessarily guarantee that these galaxies are not disc galaxies. We therefore additionally examined the morphology of those metal-poor low-mass galaxies.

Figure~\ref{lowmet} presents colour-composite images of the twelve low-mass ellipticals with the lowest inner-region [M/H] (five in the cluster-intermediate, one in the cluster-outskirts, and six in the field), obtained from the DESI Legacy Imaging Surveys. 
Two of these galaxies are suspicious in terms of their elliptical morphology and might be misclassified late-type galaxies (Hector-C901005641502503 and SAMI-9388000156). The remaining ten, however, appear to be broadly consistent with elliptical morphology, although some exhibit features that may indicate recent environmental disturbances: a faint tidal arm (Hector-W14710556504087), asymmetric faint outskirts (Hector-W348650211412907), and several dwarf companions in close proximity (Hector-C901032034000682 and C901005561503840).

Although blue elliptical or blue early-type galaxies are not a newly identified population \citep[e.g.][]{abr99,men99,im01,elm05,lee06,geo17}, this work presents a rare, systematic analysis based on spatially resolved spectroscopy of their radial variations in mean stellar age and metallicity across galaxy clusters (non-cluster-centre) and the field.
Note that most of the metal-poor low-mass galaxies mentioned above come from the Hector sample, with only one galaxy from the SAMI sample. This is presumably because, as mentioned earlier in Section~\ref{morcl}, bluer galaxies were more likely to be excluded from the elliptical class in the SAMI galaxy classification---which, unlike that of Hector, was based on colour images with a shallower imaging depth.

\begin{figure*}
\centering
\includegraphics[width=1.95\columnwidth]{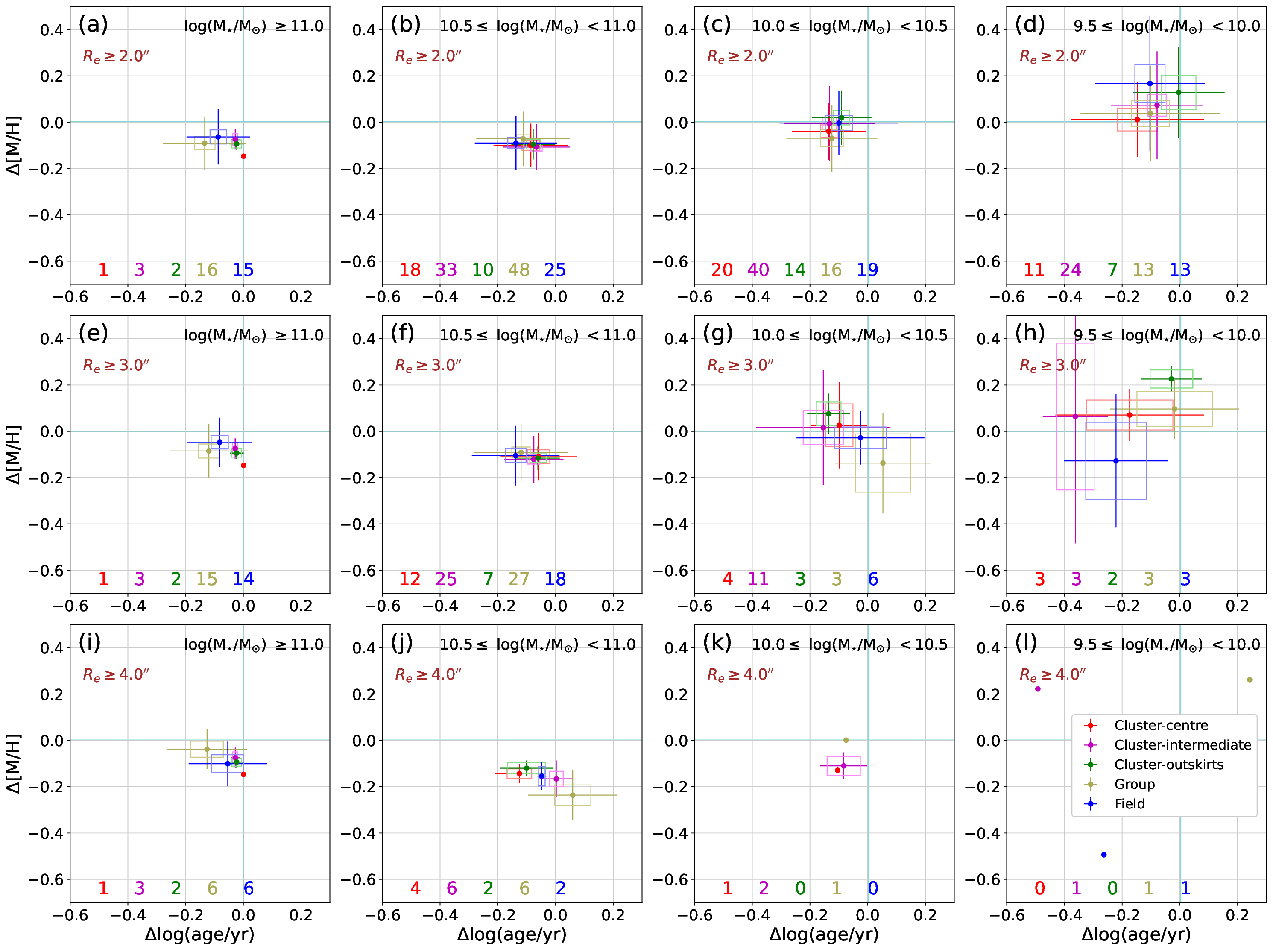}
\caption{Variation in the stellar population gradients statistics of each subsample with different effective-radius cuts. (a)--(d): The same results as panels (i)--(l) of Figure~\ref{agemet2} ($R_e \geq 2.0''$), but with expanded axis ranges for comparison. (e)--(h): The results for $R_e \geq 3.0''$. (i)--(l): The results for $R_e \geq 4.0''$.
\label{recut}}
\end{figure*}

\begin{figure*}
\centering
\includegraphics[width=1.95\columnwidth]{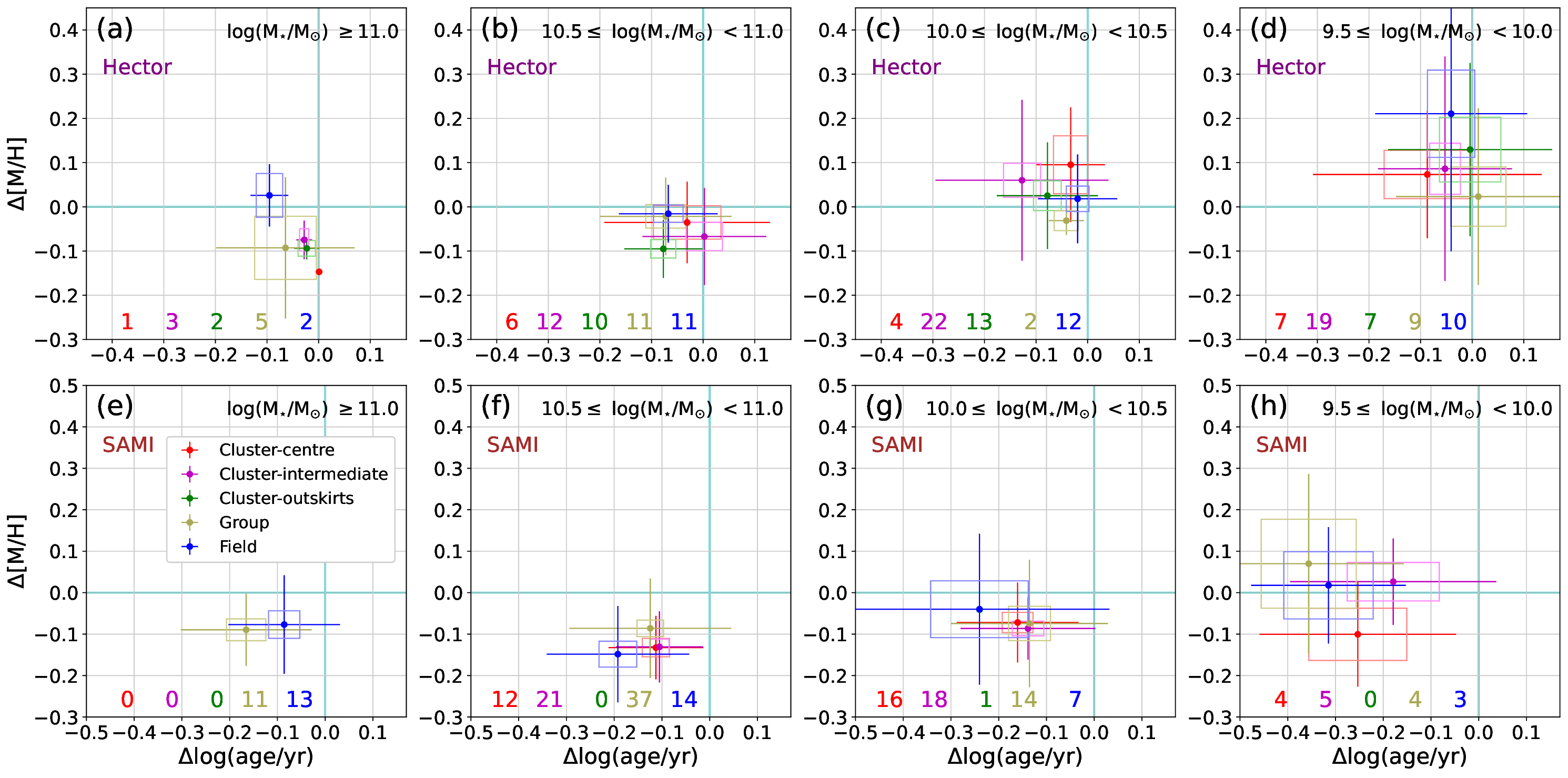}
\caption{Stellar population gradient statistics for individual subsamples of the Hector and SAMI samples, following the same format as panels (i)--(l) of Figure~\ref{agemet2}. (a)--(d): Elliptical galaxies from Hector. (e)--(h): Elliptical galaxies from SAMI.
\label{samihector}}
\end{figure*}

\begin{table*}
  \centering
  \caption{Mean stellar age (log(age/yr)) gradients of subsamples in the separately analysed Hector and SAMI datasets.}
  \label{compage}
  \begin{tabular}{ccrrrr}
  \hline
  \multicolumn{2}{c}{Stellar mass range ({\logm})} & \multicolumn{1}{c}{$> 11.0$} & \multicolumn{1}{c}{$10.5 - 11.0$} & \multicolumn{1}{c}{$10.0 - 10.5$} & \multicolumn{1}{c}{$9.5 - 10.0$} \\
  \hline
  Hector & Cluster-centre & $[0.001$ $\pm$ N/A$]$ \hspace*{2pt} $\pm$ N/A \hspace*{3pt} & $[-0.031\pm0.066]\pm0.160$ & $[-0.033\pm0.033]\pm0.066$ & $[-0.087\pm0.084]\pm0.222$ \\
  & Cluster-intermediate & $[-0.028\pm0.009]\pm0.015$ & $[0.002\pm0.035]\pm0.120$ & $[-0.127\pm0.036]\pm0.168$ & $[-0.053\pm0.030]\pm0.130$ \\
  & Cluster-outskirts & $[-0.023\pm0.017]\pm0.024$ & $[-0.077\pm0.024]\pm0.076$ & $[-0.078\pm0.027]\pm0.098$ & $[-0.004\pm0.059]\pm0.159$ \\
  & Group & $[-0.064\pm0.060]\pm0.134$ & $[-0.072\pm0.039]\pm0.128$ & $[-0.041\pm0.024]\pm0.034$ & $[0.012\pm0.054]\pm0.159$ \\
  & Field & $[-0.095\pm0.026]\pm0.036$ & $[-0.068\pm0.029]\pm0.096$ & $[-0.019\pm0.022]\pm0.077$ & $[-0.041\pm0.046]\pm0.147$ \\
  \hline
  SAMI & Cluster-centre & \multicolumn{1}{c}{N/A} & $[-0.113\pm0.028]\pm0.099$ & $[-0.160\pm0.032]\pm0.127$ & $[-0.253\pm0.103]\pm0.206$ \\
  & Cluster-intermediate & \multicolumn{1}{c}{N/A} & $[-0.105\pm0.020]\pm0.091$ & $[-0.139\pm0.033]\pm0.141$ & $[-0.179\pm0.096]\pm0.216$ \\
  & Cluster-outskirts & \multicolumn{1}{c}{N/A} & \multicolumn{1}{c}{N/A} & $[-0.240$ $\pm$ N/A$]$ \hspace*{2pt} $\pm$ N/A \hspace*{3pt} & \multicolumn{1}{c}{N/A} \\
  & Group & $[-0.165\pm0.041]\pm0.137$ & $[-0.124\pm0.028]\pm0.169$ & $[-0.136\pm0.044]\pm0.164$ & $[-0.356\pm0.099]\pm0.199$ \\
  & Field & $[-0.086\pm0.033]\pm0.117$ & $[-0.192\pm0.039]\pm0.149$ & $[-0.240\pm0.102]\pm0.272$ & $[-0.315\pm0.094]\pm0.162$ \\
  \hline
  \end{tabular}
\end{table*}

\begin{table*}
  \centering
  \caption{Mean stellar metallicity ([M/H]) gradients of subsamples in the separately analysed Hector and SAMI datasets.}
  \label{compmet}
  \begin{tabular}{ccrrrr}
  \hline
  Hector & Cluster-centre & $[-0.147$ $\pm$ N/A$]$ \hspace*{2pt} $\pm$ N/A \hspace*{3pt} & $[-0.035\pm0.038]\pm0.092$ & $[0.095\pm0.066]\pm0.130$ & $[0.073\pm0.055]\pm0.144$ \\
  & Cluster-intermediate & $[-0.075\pm0.025]\pm0.043$ & $[-0.067\pm0.032]\pm0.110$ & $[0.060\pm0.038]\pm0.182$ & $[0.086\pm0.058]\pm0.254$ \\
  & Cluster-outskirts & $[-0.094\pm0.018]\pm0.025$ & $[-0.095\pm0.021]\pm0.066$ & $[0.025\pm0.034]\pm0.121$ & $[0.129\pm0.073]\pm0.196$ \\
  & Group & $[-0.093\pm0.071]\pm0.160$ & $[-0.022\pm0.027]\pm0.088$ & $[-0.031\pm0.023]\pm0.032$ & $[0.023\pm0.067]\pm0.200$ \\
  & Field & $[0.026\pm0.049]\pm0.071$ & $[-0.016\pm0.020]\pm0.065$ & $[0.018\pm0.029]\pm0.100$ & $[0.211\pm0.099]\pm0.311$ \\
  \hline
  SAMI & Cluster-centre & \multicolumn{1}{c}{N/A} & $[-0.133\pm0.022]\pm0.076$ & $[-0.072\pm0.024]\pm0.097$ & $[-0.100\pm0.063]\pm0.126$ \\
  & Cluster-intermediate & \multicolumn{1}{c}{N/A} & $[-0.131\pm0.019]\pm0.086$ & $[-0.086\pm0.018]\pm0.075$ & $[0.027\pm0.046]\pm0.104$ \\
  & Cluster-outskirts & \multicolumn{1}{c}{N/A} & \multicolumn{1}{c}{N/A} & $[-0.041$ $\pm$ N/A$]$ \hspace*{2pt} $\pm$ N/A \hspace*{3pt} & \multicolumn{1}{c}{N/A} \\
  & Group & $[-0.090\pm0.026]\pm0.087$ & $[-0.086\pm0.020]\pm0.120$ & $[-0.074\pm0.041]\pm0.154$ & $[0.070\pm0.107]\pm0.216$ \\
  & Field & $[-0.077\pm0.033]\pm0.119$ & $[-0.148\pm0.031]\pm0.116$ & $[-0.040\pm0.069]\pm0.182$ & $[0.018\pm0.081]\pm0.140$ \\
  \hline
  \end{tabular}
\end{table*}

\section{DISCUSSION}\label{discuss}

The differences in stellar populations as a function of stellar mass in the cluster-centre (panel (k) in Figure~\ref{agemet1}) or as a function of environment for the most massive ellipticals (panel (i) in Figure~\ref{agemet2}) are relatively well established, although caution is needed for some subsamples with small sample sizes.
In contrast, less massive ellipticals in the non-cluster-centre environments show more complicated variations with stellar mass and environment. This complexity implies that these galaxies are likely to have experienced diverse and extended evolutionary processes up to recent times. The most massive ellipticals ({\logm} $\geq 11.0$) or the ellipticals located in the cluster-centre, however, may have entered a stable evolutionary phase at a relatively early epoch.

In Figure~\ref{agemet2}, elliptical galaxies were found to generally exhibit more negative metallicity gradients with increasing stellar mass, turning positive toward the low-mass end ($9.5 \leq$ {\logm} $<10.0$). The implications of this result have already been discussed in Section~\ref{stat}, where it was attributed to less massive galaxies being more sensitive to environmental effects \citep{pen10,woo13,kaw17}. 
This may appear to contradict the results of \citet{san20}, who reported that metallicity gradients become shallower with increasing stellar mass; however, it is worth mentioning that their sample was restricted to passive central galaxies, and the statistical significance of their result was fairly low. In contrast, \citet{par21} found that more massive galaxies exhibit steeper negative metallicity gradients, which is in good agreement with our results. Note, however, that the conditions of \citet{par21} do not exactly match those of our work either---particularly the radial range over which the gradients were computed.

While the mass dependence of metallicity gradients holds across the entire stellar mass range in the cluster-centre (panel (k) in Figure~\ref{agemet2}), the most massive ellipticals ({\logm} $\geq 11.0$) in the non-cluster-centre environments appear to deviate slightly from it, often showing less negative metallicity gradients than ellipticals with $10.5 \leq$ {\logm} $<11.0$ (panels (l) and (o) in Figure~\ref{agemet1}).
This appears to partially align with previous studies suggesting that the most massive ellipticals can exhibit peculiar stellar population and structural properties \citep{von07,lou09,lab14}; however, since such peculiarities have mainly been reported for BCGs, whereas in our results it is rather the galaxies outside cluster centres that show this behaviour, the correspondence cannot be considered exact. Moreover, we caution that these differences are not statistically significant in our limited sample. Thus, further in-depth investigation with a larger sample would be needed to clarify the relationship between the peculiarity of giant ellipticals and their environment.

A number of previous studies have suggested that the properties of elliptical or early-type galaxies differ depending on environment, implying possible differences in their formation processes as well \citep[e.g.][]{tho05,van05,ber06,del06,nie10,ret10} \citep[but see also][]{gob08,hue13a,hue13b,sar17}.
In our results, the contrasting stellar population gradients of the most massive ellipticals in the cluster-centre and in the field (panel (i) in Figure~\ref{agemet2}) hint at possible differences in their formation histories, although large uncertainties warrant caution in their interpretation. The flat age gradient and negative metallicity gradient observed in the cluster-centre elliptical support a formation scenario involving an intense starburst followed by rapid quenching of star formation. Although this galaxy may have undergone continuous minor mergers, it is unlikely that it experienced late major mergers, as such events would not preserve the negative metallicity gradient \citep[e.g.][]{kob04,dim09,ibr25}.
This result is consistent with the well-established understanding that high velocity dispersion in cluster centres makes galaxy mergers less likely except for brightest cluster galaxies \citep{ost80,ghi98,jia12}.

By contrast, the most massive ellipticals in the field exhibit, on average, negative age gradients and flat metallicity gradients. This is suggestive of the possibility that they may have often experienced relatively late major merger events, which efficiently redistribute stars and tend to erase metallicity gradients. If these major mergers were gas-rich, additional star formation followed by inside-out quenching---known to be more prevalent in low-density environments \citep{fin18,lin19,blu20,wan22}---would naturally lead to negative age gradients. The difference in stellar population gradients between the cluster-centre and the field is consistent with that found by \citet{fer19} between their cluster and GAMA samples when stellar mass is controlled, although their GAMA sample likely includes group members.
Notably, in our results, the most massive ellipticals in the cluster-intermediate, the cluster-outskirts and the group show metallicity gradients that are broadly intermediate between those observed in the cluster-centre and in the field. This result could be interpreted as indicating that elliptical galaxies may undergo evolutionary processes in cluster infall regions or groups that are distinct from those operating in cluster centres or in the field \citep[pre-processing; e.g.][]{fuj04,hai15}.
However, we reiterate that these scenarios are not based on statistically significant differences, and should be understood only as tentative possibilities. Confirmation with a larger sample will be essential in future studies.

As presented in panel (l) of Figure~\ref{agemet2}, on average, low-mass ellipticals ($9.5 \leq$ {\logm} $< 10.0$) located in the cluster-outskirts and the field commonly show positive metallicity gradients ($[0.130\pm0.074]\pm0.196$ and $[0.167\pm0.080]\pm0.293$, respectively), whereas low-mass ellipticals in the cluster-centre display flat metallicity gradients ($[0.009\pm0.049]\pm0.161$). In the previous section, we demonstrated that this difference arises from the absence of low-mass ellipticals with metal-poor ([M/H] $<-0.5$) inner regions in the cluster-centre and in the group. 
As discussed in Section~\ref{lowmetell}, this can be naturally explained if such galaxies originate from pristine gas accretion or gas-rich mergers, since cold gas is unlikely to survive in high ram-pressure environments such as cluster centres.

These results, however, raise a question: why are there no low-mass ellipticals with metal-poor inner regions in the cluster-centre? Low-mass ellipticals with young and metal-poor inner regions are observed even in the cluster-intermediate environment, which are very close to the cluster-centre. It is reasonable to expect that many galaxies in the cluster-intermediate and the cluster-outskirts will eventually fall into the cluster-centre over time. If so, the cluster-centre should also host the descendants of low-mass ellipticals with young and metal-poor inner regions. While their stellar populations would naturally age with time, it remains unclear how their inner metallicities would increase as well.

One plausible explanation is that low-mass ellipticals with young and metal-poor inner regions lie in an intermediate evolutionary phase between strangulation \citep[e.g.][]{lar80,bal00,bek02,kaw08,pen15} and ram-pressure stripping \citep[e.g.][]{far80,aba99,kro08,mcc08,bek09,bos22}. In this scenario, while the gas reservoirs in their halos may have already been removed in the cluster outskirts (strangulation), these galaxies could still retain some cold gas in their inner regions until they experience ram-pressure stripping in the cluster centres---consistent with the outside-in quenching commonly observed in cluster galaxies \citep[e.g.][]{owe19,sch19,wan22}. Consequently, metal enrichment may continue during this phase, such that by the time they reach the cluster-centre, their stellar populations have already become old and relatively metal-rich. The star formation signatures detected in metal-poor low-mass ellipticals in the cluster-intermediate and the cluster-outskirts (Figure~\ref{lowmass}) are consistent with this scenario.

Given the limited size of our current sample, due caution should be exercised regarding statistical fluctuations, as already noted. The number of low-mass ellipticals in the cluster-centre is only 11, which may not be sufficient to robustly conclude that low-mass ellipticals with metal-poor inner regions are entirely absent in this environment. 
When randomly drawing a sample of the same size as the cluster-centre low-mass ellipticals from the low-mass ellipticals in the cluster-intermediate, the cluster-outskirts, and the field, and checking whether the sample includes any galaxy with [M/H] $< -0.5$, we found that in 9,556 out of 10,000 trials, at least one such galaxy was included. That is, the probability that the complete absence of metal-poor galaxies among the cluster-centre low-mass ellipticals in our result occurred by chance is $4.44\%$. Although this is a small probability, it corresponds only to marginal statistical significance ($2.0 \sigma$).
A more reliable conclusion may be reached once the Hector Galaxy Survey is completed, which is expected to increase the Hector sample size by nearly an order of magnitude, potentially improving the statistical precision by a factor of $2 - 3$.

Another point to consider is progenitor bias. Although the present-day properties of low-mass ellipticals in the cluster-centre and those in non-cluster-centre environments---such as morphology and stellar mass---appear similar, they may not necessarily share the same evolutionary pathways. As an extreme example, elliptical galaxies currently residing in the cluster-centre may not have been ellipticals at the time of their infall into the cluster. Even if they were, the low-mass ellipticals now observed in the cluster-centre probably entered clusters at very early epochs, whereas those in the cluster-intermediate and the cluster-outskirts are likely late infallers. Since evolutionary processes can vary with cosmic time \citep[e.g.][]{ruh09,con14,gen14,kav17,and18,mar21}, the present-day cluster-centre low-mass ellipticals may not necessarily have undergone a phase characterised by young and metal-poor inner regions.

The main results of this paper are based on an analysis of elliptical galaxies with effective radii of at least 2 arcsec. However, as shown in Figure~\ref{smear}, this cannot be regarded as a sufficiently conservative criterion for avoiding PSF smearing effects. Although PSF smearing can only flatten existing gradients rather than create spurious ones, it is nevertheless worth examining how much our key results change when different effective-radius thresholds are adopted, given that our results may still be subject to non-negligible PSF smearing effects.
Figure~\ref{recut} compares the (i)--(l) panels of Figure~\ref{agemet2}, which present the key results of this study, using different effective-radius cuts. Increasing the threshold from 2 to 3 arcsec already leads to a substantial reduction in the low-mass galaxy sample and a corresponding increase in scatter. Nevertheless, the overall trend remains largely unchanged: the metallicity gradients, which are negative at {\logm} $\geq 10.5$, become progressively flatter or even positive towards lower masses. However, with a 4 arcsec cut, only three galaxies remain in the lowest-mass bin, making it difficult to draw any meaningful conclusions about the trend.
For the most massive ellipticals, there is little change in the sample between the 2 and 3 arcsec cuts. With a 4 arcsec cut, the numbers of group and field ellipticals decrease substantially, but the relative positions of cluster-centre and field ellipticals remain unchanged. One notable change, however, is that the metallicity gradients in the cluster-intermediate and group environments become shallower than those in the field, although the differences remain within the uncertainties.
In summary, applying more stringent size cuts substantially increases the statistical uncertainties, but the overall trends remain largely unchanged.

Finally, we note that the Hector and SAMI datasets used in this study were processed and analysed using similar methods, but are not fully homogeneous, as illustrated by differences in the selection of elliptical galaxies. 
Figure~\ref{samihector} compares the key results when the two datasets are presented separately, with the corresponding values summarised in Tables~\ref{compage} and \ref{compmet}. Since the SAMI sample contains no cluster galaxies with stellar masses above $10^{11}$ {\msol} (most of them failed the outer-region fibre bundle coverage criterion), comparisons between environments for these galaxies are possible only with the Hector sample, which yields results consistent with those obtained from the combined sample. The two samples also show a consistent trend in the mass dependence of metallicity gradients, with $\Delta$[M/H] becoming progressively higher towards lower stellar masses. Nevertheless, there are non-negligible differences between the Hector and SAMI results: at a given stellar mass bin, SAMI ellipticals tend to have more negative or less positive gradients in both age and metallicity than their Hector counterparts. This difference is most pronounced among low-mass ellipticals ($9.5\leq$ {\logm} $<10.0$); for example, Hector low-mass field ellipticals have the mean age gradient of $[-0.041\pm0.046]\pm0.147$ and the mean metallicity gradient of $[0.211\pm0.099]\pm0.311$, while SAMI low-mass field ellipticals have the mean age gradient of $[-0.315\pm0.094]\pm0.162$ and the mean metallicity gradient of $[0.018\pm0.081]\pm0.140$.
In other words, SAMI contains considerably fewer low-mass ellipticals with young and metal-poor inner regions than Hector. This is consistent with the finding in Section~\ref{lowmetell} that 11 of the 12 low-mass ellipticals with the lowest inner-region metallicities are from the Hector sample.
Overall, the differences between Hector and SAMI do not appear to affect the broader picture of how stellar population gradients in ellipticals depend on stellar mass and environment. Rather, they raise the question of whether the aforementioned metal-poor low-mass ellipticals are correctly classified as ellipticals. This is potentially an important issue, and addressing it would require structural analyses based on deeper imaging. Until then, the metal-poor low-mass ellipticals identified in this paper should be regarded as galaxies that appear morphologically consistent with ellipticals in the currently available data, but that might be excluded from the elliptical sample if deeper imaging or more stringent classification criteria were applied.

\section{CONCLUSIONS}\label{conclude}

Based on early observations from the Hector Galaxy Survey, supplemented with the SAMI Galaxy Survey data, we investigated the stellar populations of elliptical galaxies by separating their inner regions ($R \leq R_e$) and outer regions ($R_e < R \leq 2R_e$), as a function of stellar mass and environment. Systematic comparisons of stellar populations and their gradients across cluster centres, infall regions, groups and the field yield the following main results.
\begin{itemize}
  \item[(1)] Elliptical galaxies tend to have more negative metallicity gradients with increasing stellar mass, turning positive toward the low-mass end ($9.5 \leq$ {\logm} $<10.0$), likely because less massive galaxies are more susceptible to environmental effects. However, the most massive ellipticals ({\logm} $\geq 11.0$) outside cluster centres appear to deviate slightly from this trend, showing less negative metallicity gradients than ellipticals with $10.5 \leq$ {\logm} $<11.0$. Given the small number of galaxies in this mass range, however, the deviation carries substantial statistical uncertainty and should therefore be treated with caution.
  \item[(2)] The sole massive elliptical ({\logm} $\geq 11.0$) in cluster centres exhibits a flat age gradient alongside a negative metallicity gradient, whereas ellipticals of similar mass in the field show negative age gradients but flat metallicity gradients, on average. This contrast hints at a possible difference in the typical evolutionary pathways of massive ellipticals between dense cluster centres and lower-density environments: cluster-centre systems appear more consistent with early, intense starbursts followed by rapid quenching, while field systems appear more consistent with relatively late, often gas-rich major mergers. The most massive ellipticals in infall regions and groups display broadly intermediate properties between these two extremes. However, given that the most massive ellipticals are represented by only a handful of galaxies in our sample (just one in cluster centres), this possibility cannot be tested statistically and should be regarded as speculative.  
  \item[(3)] Low-mass ellipticals ($9.5 \leq$ {\logm} $< 10.0$) tend to have older and more metal-rich inner regions as they approach cluster centres and groups, on average. This trend is driven by the fact that metal-poor ([M/H] $<-0.5$) systems in this mass range are found only in the non-cluster-centre and non-group environments in our sample. Although a small fraction of potentially misclassified late-type galaxies may have been included, most of these objects appear more consistent with elliptical morphology. The combination of low metallicities, relatively young ages, star-forming signals and sometimes disturbed outer morphologies in these galaxies is consistent with recent accretion of metal-poor gas, either through pristine gas inflows or gas-rich mergers. Such events are expected to be less frequent in dense environments, particularly near the centres of massive clusters, which may help to explain why metal-poor low-mass ellipticals in our sample are found only in the intermediate and outskirts regions of clusters, or in the field. However, whether these galaxies can genuinely be classified as elliptical galaxies may be open to debate.
\end{itemize}

Taken together, our results show that the stellar population gradients of elliptical galaxies are substantially shaped by both stellar mass and environment. More massive ellipticals appear to be less susceptible to environmental disturbances, a trend that is most consistently observed in cluster centres.
The formation processes of massive ellipticals may have differed across cluster centres, cluster infall regions, groups, and the field, although the discrepancy is not statistically significant. Meanwhile, low-mass ellipticals with young and metal-poor inner regions that often show signs of star formation are not found in cluster centres or groups, suggesting that metal-poor gas accretion onto these galaxies may occur preferentially in less dense environments.

A key caveat to our results is the limited sample size. The dataset used in this study is unprecedented in that it systematically covers galaxies in cluster centres, cluster infall regions, groups, and the field, extending out to at least two effective radii for each target. However, the current dataset represents only an early subset of the full Hector Galaxy Survey. Given the relatively small sample size---even when supplemented by the SAMI Galaxy Survey---dividing the data into subsamples inevitably leads to large statistical uncertainties. As a result, despite the substantial amount of information that could, in principle, be extracted from our statistical analyses, only a subset of trends can be robustly established in this work, particularly for the most massive ellipticals across different environments. Once the full Hector Galaxy Survey sample becomes available, we expect to obtain results with substantially improved reliability and to uncover additional trends that are currently obscured by statistical uncertainty.

\section*{Acknowledgements}

JHL acknowledges support from the National Research Foundation of Korea (NRF) grant funded by the Korea government(MSIT) (No.~2022R1A2C1004025).
SO acknowledges support from the Korean NRF (RS-2023-00214057; RS-2025-00514475).
KO acknowledges support from the National Research Foundation of Korea (NRF) grant funded by the Korea government (MSIT) (RS-2025-00553982).
AR recognizes the support from the Australian Research Council Centre of Excellence in Optical Microcombs for Breakthrough Science (project number CE230100006), funded by the Australian Government.
SMS acknowledges funding from the Australian Research Council (DE220100003). 
ST acknowledges the support from the Royal Thai Government Scholarship and the University of Sydney Postgraduate Research Supplementary Scholarship.
This research was supported by the Korea Astronomy and Space Science Institute under the R{\&}D program (Project No.~2026-1-831-01) supervised by the Korea AeroSpace Administration.
Parts of this research were conducted by the Australian Research Council Centre of Excellence for All Sky Astrophysics in 3 Dimensions (ASTRO3D), through project number CE170100013.

The Hector Galaxy Survey is based on observations made at the Anglo-Australian Telescope (AAT). We acknowledge the traditional owners of the land on which the AAT stands, the Gamilaraay people, and pay our respects to elders past and present. The Hector multi-object integral field spectrograph instrument was built jointly by the University of Sydney and Macquarie University nodes of the Astralis Astronomical Instrumentation Consortium (https://astralis.org.au/) , with additional financial contributions from the Australian National University and University of Western Australia and supported by the Australian Research Council through grants LE170100242, LE190100018 and FT180100231. The Hector input catalogue is based on data taken from the WAVES Survey, Sloan Digital Sky Survey, GAMA Survey, 2dFGRS and Skymapper Southern Sky Survey. The Hector Galaxy Survey research was supported by the Australian Research Council Centre of Excellence for ASTRO3D, and other participating institutions. The Hector Galaxy Survey website is https://hector.survey.org.au/. The Hector Galaxy Survey makes use of Data Central services (datacentral.org.au).

The SAMI Galaxy Survey were supported by the Australian Research Council Centre of Excellence for ASTRO 3D, the Australian Research Council Centre of Excellence for All-sky Astrophysics (CAASTRO; ARC project number CE110001020), and by participating institutions. The SAMI Galaxy Survey is based on observations made at the AAT. The SAMI instrument was developed jointly by the University of Sydney and the Australian Astronomical Observatory. The SAMI input catalogue is based on data taken from the Sloan Digital Sky Survey, the GAMA survey, and the VST ATLAS survey. The SAMI Galaxy Survey website is sami-survey.org. 

The DESI Legacy Imaging Surveys consist of three individual and complementary projects: the Dark Energy Camera Legacy Survey (DECaLS), the Beijing-Arizona Sky Survey (BASS), and the Mayall z-band Legacy Survey (MzLS). DECaLS, BASS and MzLS together include data obtained, respectively, at the Blanco telescope, Cerro Tololo Inter-American Observatory, NSF's NOIRLab; the Bok telescope, Steward Observatory, University of Arizona; and the Mayall telescope, Kitt Peak National Observatory, NOIRLab. NOIRLab is operated by the Association of Universities for Research in Astronomy (AURA) under a cooperative agreement with the National Science Foundation. Pipeline processing and analyses of the data were supported by NOIRLab and the Lawrence Berkeley National Laboratory (LBNL). Legacy Surveys also uses data products from the Near-Earth Object Wide-field Infrared Survey Explorer (NEOWISE), a project of the Jet Propulsion Laboratory/California Institute of Technology, funded by the National Aeronautics and Space Administration. Legacy Surveys was supported by: the Director, Office of Science, Office of High Energy Physics of the U.S. Department of Energy; the National Energy Research Scientific Computing Center, a DOE Office of Science User Facility; the U.S. National Science Foundation, Division of Astronomical Sciences; the National Astronomical Observatories of China, the Chinese Academy of Sciences and the Chinese National Natural Science Foundation. LBNL is managed by the Regents of the University of California under contract to the U.S. Department of Energy. The complete acknowledgments can be found at https://www.legacysurvey.org/acknowledgment/.

This research used the pPXF method and software by \citet{cap04}, as upgraded in \citet{cap17}. 

\section*{Data Availability}

The Hector Galaxy Survey data are not yet publicly available.
The SAMI Galaxy Survey (https://sami-survey.org/) and DESI Legacy Survey (https://www.legacysurvey.org/) data used in this paper are all publicly available.



\bibliographystyle{mnras}
\bibliography{reflist}


\bsp	
\label{lastpage}
\end{document}